%% file: main_arxiv.tex
\documentclass{article}
\usepackage{graphicx} 
\usepackage[utf8]{inputenc} 
\usepackage[T1]{fontenc}    
\usepackage{hyperref}       
\usepackage{url}            
\usepackage{booktabs}       
\usepackage{rotating}   
\usepackage{makecell}   
\usepackage{amsfonts}       
\usepackage{nicefrac}       
\usepackage{microtype}      
\usepackage{xcolor}         
\usepackage[]{mdframed}
\usepackage{graphicx}
\usepackage{adjustbox}
\usepackage{amsmath,amsfonts,bm,amssymb,amsthm}
\usepackage{svg}
\usepackage[utf8]{inputenc}
\usepackage{mathtools}
\usepackage[symbol]{footmisc}

\usepackage{pdfpages}
\usepackage{pdflscape}
\usepackage{pgffor}
\usepackage{tabularx,booktabs}
\usepackage{bm}
\usepackage{subfigure}
\usepackage{subcaption}
\usepackage{wrapfig}
\usepackage[round, authoryear]{natbib}
\usepackage[utf8]{inputenc}
\usepackage[T1]{fontenc}
\usepackage{lscape}
\usepackage{algorithm}
\usepackage{algorithmic}
\usepackage{caption}
\usepackage{multirow}
\usepackage{bbm}
\definecolor{revision}{rgb}{0.35,0.35,0.8}
\usepackage{placeins}
\usepackage[toc,page]{appendix}
\usepackage[margin=1in]{geometry}
\usepackage{indentfirst}
\usepackage{enumitem}
\usepackage{cancel}
\usepackage{authblk}

\theoremstyle{definition}

\theoremstyle{remark}

\title{Emergent oscillations as a phase code for sequential memory in recurrent networks}

\author[1]{Songhan Zhang}
\author[1]{ShiNung Ching}
\affil[1]{Department of Electrical and Systems Engineering, Washington University in St. Louis}

\date{}

\begin{document}

\maketitle

\section*{Abstract}
Oscillations are a ubiquitous feature of neural activity, present at rest and during cognitive tasks, even those devoid of overt periodic structure. Yet their functional meaning remains unclear. While much is known about the biophysical mechanisms that generate neural oscillations, less is known about why such oscillations manifest and what they contribute to neural computation. From a theoretical perspective, models with oscillatory priors can be trained to perform complex tasks, establishing a level of sufficiency for oscillation-based computation. But are such dynamics discovered in the absence of an oscillatory prior, and what do they provide that non-oscillatory dynamics cannot? Here, we interrogate these questions through top-down modeling and analysis of neural networks, in the domain of sequential working memory.  We show that in this domain, oscillatory dynamics enable generalizable and scalable maintenance of memoranda. We do this by first establishing that networks trained on a complex, combinatorial working memory task overwhelmingly find such dynamics as a preferred solution. We then elucidate the mathematical principles by which such coding becomes effective. Interestingly, we further observe that such networks are significantly aided by the presence of transmission delays, such as those found in biological circuits. This indicates that these latencies may act as an important structural regularizer that steers the network toward these functionally favorable dynamics.

\section{Introduction}

Oscillatory rhythms are one of the earliest \citep{berger1929uber,adrian1934berger} and most ubiquitously characterized forms of brain dynamics, and have long been regarded as central to neural computation and cognitive function \citep{buzsaki2006rhythms}. They are present at rest and during cognitive tasks, including tasks with no overt periodic structure. Many empirical studies point to a role for such dynamics in neural information processing. Hippocampal place cells fire at progressively earlier phases of the theta rhythm as an animal crosses a place field \citep{okeefe1993phase, skaggs1996theta}, and the spatial periodicity of grid cells degrades when theta is reduced \citep{koenig2011spatial}. Transient gamma and beta bursts accompany the encoding and readout of working memory \citep{lundqvist2016gamma}, and prefrontal neurons carry information about the order of remembered objects in the phase of their firing \citep{siegel2009phase}, to name just a few.

Theoretical neuroscience has sought to understand the linkages between oscillations and brain function, and many hypotheses have been developed. Nested theta--gamma cycles have been proposed to multiplex sequential memories, with each item occupying its own gamma subcycle \citep{lisman1995storage,lisman2013theta}. Phase-locking across regions may mediate the routing of information through cortex, as in the communication-through-coherence hypothesis \citep{fries2005mechanism}. Banks of oscillators at different frequencies may encode time intervals and track displacement through their phase relationships \citep{miall1989storage,matell2004cortico,burgess2007oscillatory}. More broadly, hippocampal rhythms have been cast as a means by which sensory perception can be organized and paced \citep{buzsaki2018spaceandtime}. In this sense, cortical rhythms have been advanced as a computational scaffold for cognitive function. While these frameworks have been productive, they begin by presuming existence of the oscillation and building explanations outward from that assumption. The question that remains is whether such dynamics would be favored as a solution in the first place. In other words, not that oscillations \emph{could} implement function, but why they \emph{should}.

Modeling frameworks have probed the mechanistic and computational basis of oscillations along two tracks. In the first, task-optimized recurrent networks reproduce features of neural oscillations. In these studies, however, periodicity typically enters through the task or the training itself, for instance through inputs or targets that are parameterized in oscillatory bases, so that the formation of oscillatory dynamics is in essence supervised \citep{sussillo2009generating,vincent2020learning,Maheswaranathanetal2019,pals2024dynamical,zemlianova2024dynamical}. In the second, oscillations are built directly into the architecture, by implementing coupled Kuramoto oscillators \citep{kuramoto1975self,miyato2025artificial}, recurrent transitions governed by second-order differential equations that act as waves \citep{rusch2021cornn,keller2023neural}, or complex-valued state-space-models with pre-configured oscillatory priors \citep{lu2026state}. A related line of work in machine learning constrains recurrent weights to be orthogonal or unitary, so that the dynamics are rotations by construction. Such networks show that orthogonal dynamics favor long-lasting memory \citep{uRNN,recurrentorthogonal}. These approaches provide important demonstrations of how networks can compute with oscillatory dynamics. 

A separate branch of circuit modeling investigates how intrinsic biological constraints, such as transmission delays, excitatory-inhibitory balance and cellular adaptation, spontaneously yield oscillatory dynamics. Delayed feedback has long been known to promote oscillations \citep{delay}. Mean-field analyses established that the interplay between sparse connectivity and synaptic delays drives spiking networks into varied rhythmic regimes \citep{brunel2000dynamics}, and that delays shape the spatiotemporal patterns of large networks \citep{roleofdelay}. Later work showed how structural properties alone dictate these dynamics, from the emergence of complex eigenvalues in random connectivity matrices \citep{landau2018macroscopic} and activity-dependent adaptation in low-rank networks \citep{zheng2026meanfield}. These frameworks establish physiological regimes in which oscillations can occur, and their associated underlying dynamics, but remain largely agnostic to their computational utility.

\paragraph*{Memory does not obviously require oscillation}
Working memory is an especially interesting domain to consider the functional salience of oscillations, since many extant theories do not rely on such dynamics. Classical models store memories as stable network states. In the discrete case, input histories are mapped one-to-one onto disjoint point attractors, as in Hopfield networks \citep{Hopfield1982} or comparable memory networks \citep{Sussillo2013}. In the continuous case, low-dimensional continuous attractors have long been proposed as robust substrates for maintaining continuous variables in working memory and navigation \citep{Knierim2012, Wu2016, Khona2022}. These include line attractors for one-dimensional parametric variables \citep{Seung1996, Machens2005, Druckmann2012, Lim2013, Mante2013}, ring attractors for head direction \citep{Skaggs1994, Blair1995, Redish1996, Zhang1996, Compte2000, Wimmer2014, Peyrache2015, Kim2017, Chaudhuri2019, Turner-Evans2020, Vafidis2022}, and planar \citep{Samsonovich1997, Tsodyks1999, Conklin2005} or toroidal \citep{Fuhs2006, Guanella2007, Burak2009, Romani2015, Cueva2018, Banino2018, Gardner2022, Sorscher2023} attractors for spatial position. Despite their differences, these models share one feature: the memorandum is a single item, whether a discrete pattern or a point in a low-dimensional continuous space. It remains unclear how these mechanisms generalize to the ordinal structure demanded when remembering sequences. Here, we show that it is precisely the \emph{sequential} component of working memory that recruits oscillatory dynamics.

Consequently, a gap persists. We possess computational models demonstrating how networks with periodic priors use rhythms, and rigorous physical models detailing how biological circuits generate such dynamics. Critically, two questions remain open. First, does a network with no oscillatory prior, trained on a task with no periodic structure, discover oscillatory dynamics on its own? Second, if it does, what are the functional advantages associated with this emergence?

We address these questions in the domain of sequential working memory. We specifically engage the extensibility of memoranda, i.e., remembering sequences of variable length, composition and timing. To function effectively, such a system must keep distinct memories distinguishable over extended intervals, and it must do so for combinations it has not encountered. We train recurrent networks, with and without transmission delays, to reproduce sequences of symbols whose durations are randomized, so that the task carries no periodic structure. We report four findings: (i) Trained networks generalize to unseen sequence lengths and timings, and develop oscillations during memory retention that are absent before training. (ii) Oscillations tracks task success across training runs, and are most robust in the presence of delayed signal transmission. (iii) Within each task epoch, the learned dynamics are locally linear and rotational: the order and duration of items are written as phase, whereas item identity is carried by the direction of the input drive. (iv) Analysis shows that such phase encoding provide an efffective and robust mechanism to store all three dimensions of sequential stimuli. Together, these results provide a mechanistic argument for a functional advantage afforded by oscillations, and show how a physical constraint of neural circuits, transmission delay, may aid this dynamical solution.

\section*{Results}
\subsection*{Networks trained on an aperiodic sequence task generalize and develop oscillations}
\begin{figure}[h]
\centering
\includegraphics[width=\textwidth]{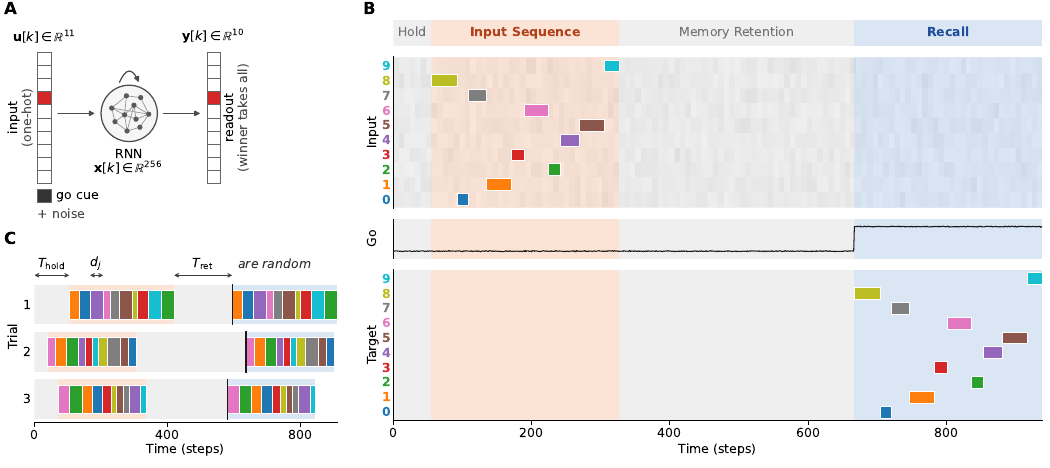}
\caption{\textbf{Schematic of the sequential memory retrieval task.}
\textbf{(A)} RNN architecture with 256 hidden units, an 11-dimensional input (10 categorical symbol channels and 1 go cue), and a 10-dimensional output.
\textbf{(B)} Input and target output timelines for an example trial. \textit{Top:} Input sequence consisting of 10 symbols (categories 0--9) with randomized durations, followed by a memory retention period and a recall window. \textit{Middle:} Go cue, modeled as a Heaviside step function. \textit{Bottom:} Target output over time. Upon receiving the go cue, the network reproduces the stored symbol sequence in order, preserving both the category and duration of each item.
\textbf{(C)} Three example trials illustrating randomized task parameters: holding epoch length ($\sim \mathcal{U}\{30, 50\}$), symbol categories ($\sim \mathcal{U}\{0, 9\}$), symbol durations ($\sim \mathcal{U}\{10, 30\}$), and memory retention epoch length ($\sim \mathcal{U}\{240, 400\}$).}
\label{sequentialmemorytask}
\end{figure}

To test how recurrent neural networks (RNNs) store and retrieve temporal sequences, we train them on a \emph{sequential memory retrieval task} (Fig.~\ref{sequentialmemorytask}). This task is inspired by the classical `copy' task in \citep{LSTM, uRNN, recurrentorthogonal}, but augmented with randomized timing. Each trial consists of a sequence of 10 consecutive symbols drawn from 10 discrete categories. The 10 categories are represented as one-hot vectors, such that they are mutually orthogonal. The presentation duration of each symbol is randomized to eliminate overt periodicity in the stimulus. Following the offset of the final stimulus, the network enters a memory-retention period of random duration during which all stimulus inputs are deactivated. An additional input channel serves as a go cue, and switches from $0$ to $1$ at the onset of recall. In response to this cue, the network is required to reproduce the complete symbol sequence in the original order and duration. All inputs have injected Gaussian noise ($\mathcal{N}(0, 0.01^2)$) at each step.

\paragraph*{Networks with and without transmission delays} 
We considered two network variants (see also Methods). The first is a standard recurrent network. The second adds heterogeneous transmission delays, motivated by the ubiquity of signal delays in biological circuits: the delay from unit $j$ to unit $i$ is drawn uniformly from $\{0, \cdots , d_{\text{max}}\}$, with $d_{\text{max}}$ ranging from 1 to 20. Delays are known to encourage oscillations \citep{delay}, although they are neither necessary nor sufficient for their emergence. They therefore provide a substrate for oscillations without imposing them, and the standard (non-delayed) network serves as a comparison that lacks this substrate. All weights were optimized by gradient descent to minimize recall error.

\begin{figure}[h]
\centering
\includegraphics[width=0.9\textwidth]{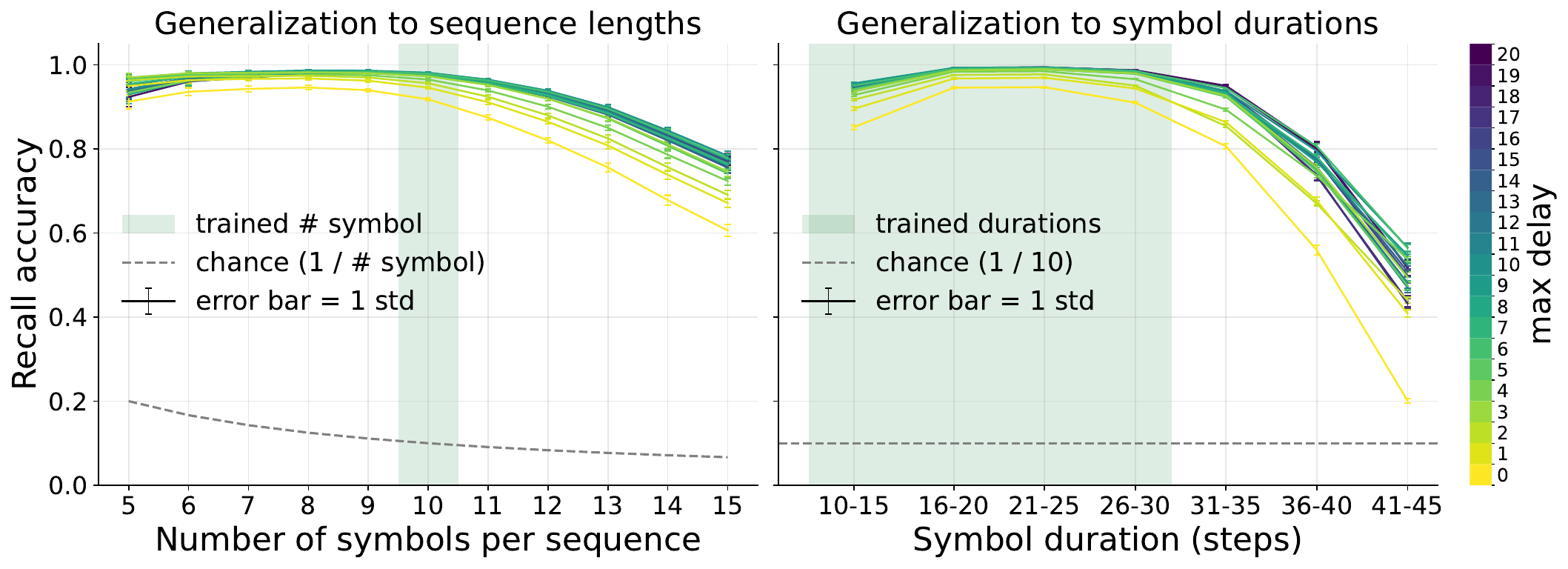}
\caption{\textbf{Compositional and temporal generalization across unobserved sequence lengths.} 
\textbf{(Left)} Recall accuracy for networks trained exclusively on 10-symbol sequences ($n_{\text{symbol}} = 10$, green shade) and evaluated out-of-distribution on sequence lengths ranging from 5 to 15 symbols. Recall accuracies are evaluated with symbol durations between 10 and 30 time steps, the same range on which the models were trained. \textbf{(Right)} Evaluated out-of-distribution on symbol durations of 31-45 time steps. Error bars denote standard deviations across 10 random seeds and $10{,}000$ evaluation trials per seed. The dashed gray line indicates the chance baseline ($1 / n_{\text{symbol}}$). Delayed RNNs consistently outperform the non-delayed model across all evaluated sequence lengths and symbol durations. }
\label{generalize}
\end{figure}

\paragraph*{Trained models exhibits strong generalization to unseen sequences} 
We successfully trained a set of twenty one models on the sequential memory retrieval task, with and without transmission delays. Successful models exhibit strong performance and generalizability. Models optimized strictly on 10-symbol inputs achieve high recall accuracy on the trained sequence length and successfully generalize to unobserved lengths ranging from 5 to 15 symbols (Fig.~\ref{generalize} left). Although recall performance gradually degrades for sequences longer than the training horizon, accuracy remains substantially above chance across all tested lengths. In addition, models achieve temporal generalization to unseen symbol durations (Fig.~\ref{generalize} right). When evaluated on up to 1.5x the maximum training symbol durations, models can maintain recall accuracy well above chance. In both evaluations, delayed architectures systematically outperform non-delayed baselines (Fig.~\ref{generalize}, colorbar), and the non-delayed RNNs were generally more difficult to train (see \textbf{Discussion} for further characterization of model trainability).

\subsection*{Oscillations manifest during memory retention in successful models}

\begin{figure}[H]
\centering
\includegraphics[width=\textwidth]{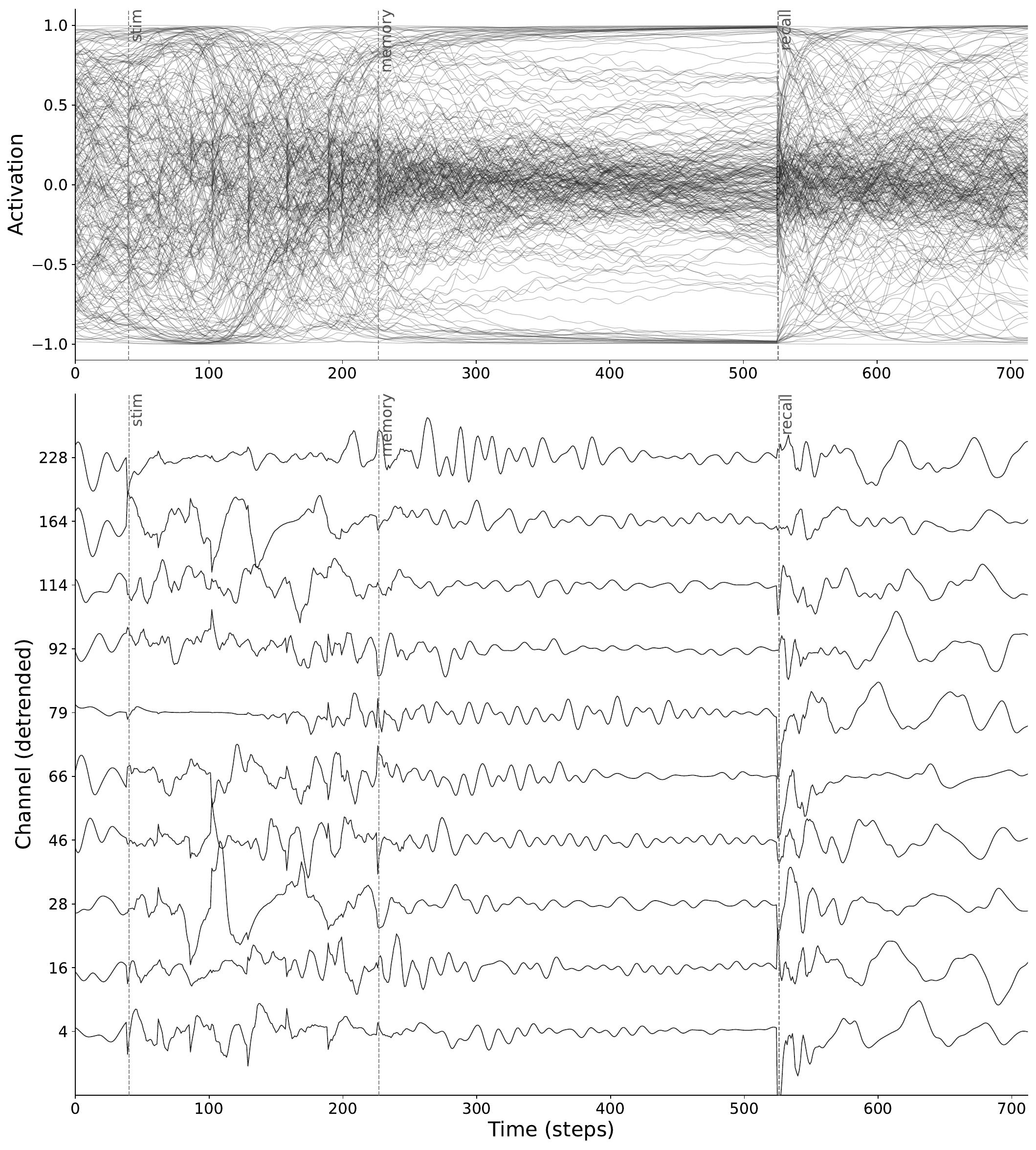}
\caption{\textbf{State dynamics of recurrent networks with heterogeneous synaptic delays.} Single-trial state activity for the Heterogeneous Delay RNN (max delay = 20 steps) on the sequential memory retrieval task. $\textbf{(Top)}$ All 256 units plotted as overlapping traces. Vertical dashed lines mark epoch boundaries. $\textbf{(Bottom)}$ Detrended dynamics of the 10 highest variance units, vertically offset for clarity. The data were detrended by computing the differences between consecutive observations (first-order differencing).}
\label{state_activation20}
\end{figure}

\begin{figure}[t]
\centering
\includegraphics[width=\textwidth]{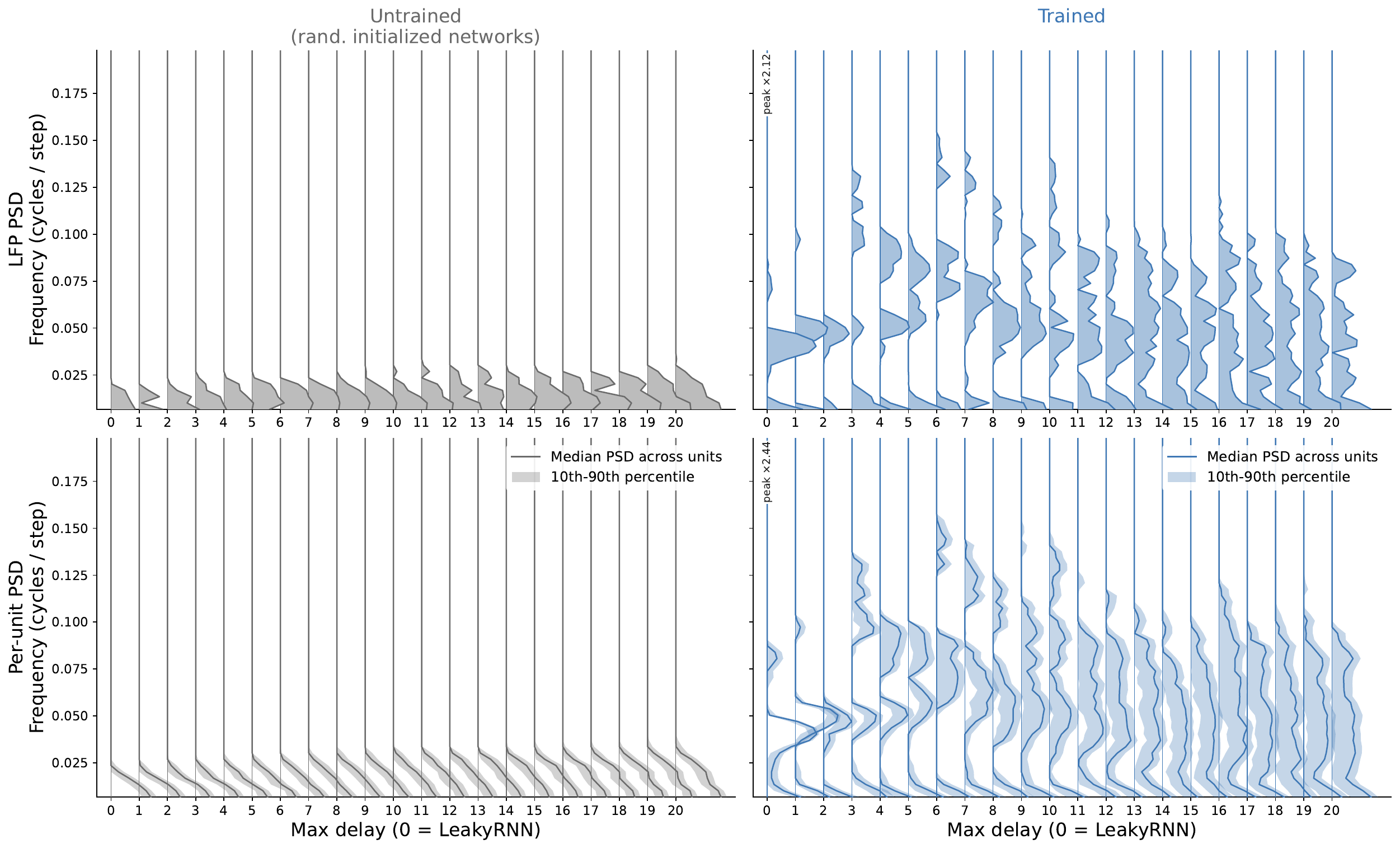}
\caption{\textbf{Power spectral densities (PSD) of RNN states during the memory retention period. } 
(\textbf{Gray}) PSD's of 21 untrained (randomly initialized) networks with different ranges of delays. 
(\textbf{Blue}) PSD's of 21 trained networks with different ranges of delays. 
(\textbf{Top row}) PSD's of sum of all units (LFP-like) in each model. 
(\textbf{Bottom row}) PSD's of individual neuron in each model. Each solid line represents the median of the PSD's, and the shaded regions mark the 10th-90th percentile. A noticeable trend is that the wider the the range of transmission delays is, the wider the peaks are. Trained models without delay have very concentrated energy in a narrow frequency band, so their PSD's are cut off for clarity of display. Power is in $\log_{10}$ scale. }
\label{psd}
\end{figure}

Importantly, successful models develop prominent oscillatory dynamics (Fig.~\ref{state_activation20}), despite the lack of periodicity in the stimuli. These dynamics emerged both with and without transmission delays. To better understand the emergence of these oscillations, we compared the learned dynamics to the baseline, untrained models. Figure~\ref{psd} depicts the power spectral density of all neurons from the 21 trains models and a matched set of 21 untrained models, with different mean delays. 
To reduce spectral leakage from the dominant low-frequency power, we prewhitened the signal by first differencing, estimated the PSD, and then recolored it by dividing by the differencing filter's power response, $4\sin^2(\pi f \Delta t)$ \citep{psd}.

\clearpage

In the  set of trained models, we see clear narrow-band structure in all cases, with different levels of frequency heterogeneity.
Longer delays are associated with a broader overall frequency spread. More importantly, trained models manifest emergent, higher narrow-band frequencies. This confirms that rhythmic dynamics emerge consistently in models optimized to enact the requirements of sequential memory retrieval. 
In the following sections, we show that intrinsic rotational dynamics are present throughout the task periods, not only during delay.

\subsection*{Generalized phase encoding of duration, category and order}
\label{sec::dmdanalysis}

We proceeded to probe the encoding scheme for how the features of each item, i.e., its identity, its duration and its position, are written into the network state. 

\begin{figure}[p]
\centering
\includegraphics[page=12, width=\textwidth]{figures/DMDmodes/duration_sweep/stim_dmdc_mode_3D_per_symbol_pos5_sym5_delay_embed_projected_alltrials.pdf}
\includegraphics[page=1, width=\textwidth]{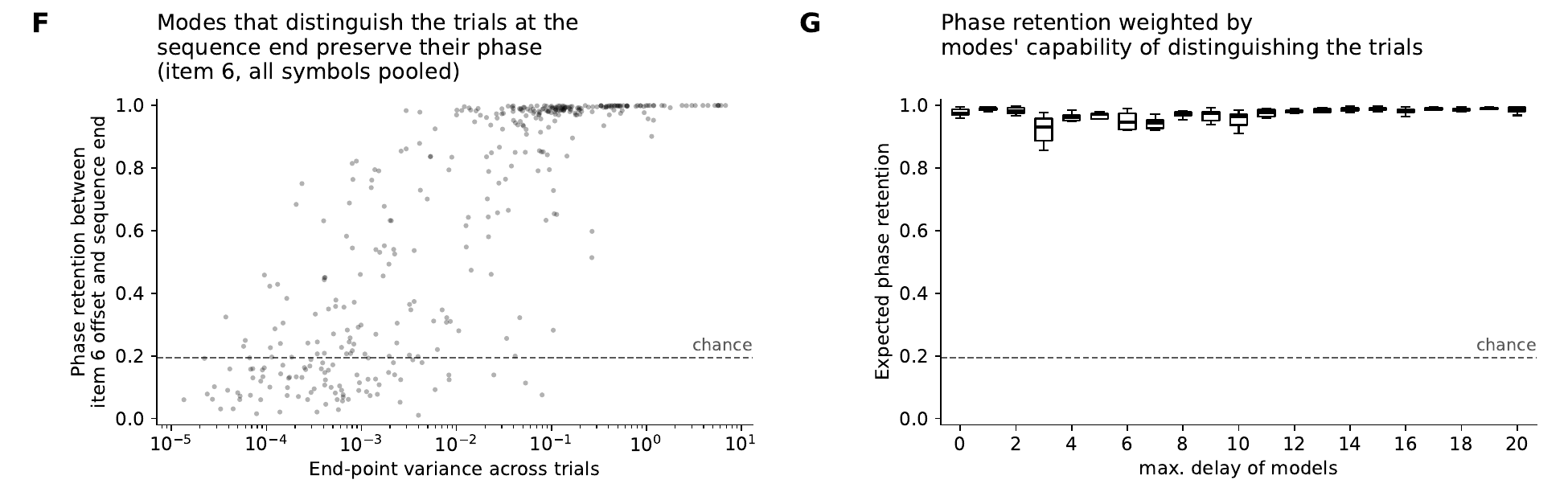}
\captionsetup{font=small}
\caption{\textbf{Encoding of symbol duration.}
\textbf{(A)}: Duration-sweep protocol: the category sequence $0,1,\dots,9$ is presented with the duration $\ell_6$ of the sixth symbol (category 5) varied from 10 to 30 time steps.
\textbf{(B)}: 3D trajectories of a representative stimulus-epoch oscillatory mode across time, real, and imaginary axes, together with their real-part projection, color-coded by $\ell_6$. The highlighted segment marks the sixth symbol (up to 30 steps), over which trajectories coincide until step 10 before diverging.
\textbf{(C)}: Complex-plane view of the highlighted segment in panel B. Trajectories rotate around the fixed point $z_6^*$ at an angular rate of $\arg\lambda_{11}$ per step (Eq.~\ref{eq:hold}), setting duration-dependent starting points for the next symbol.
\textbf{(D)}: Post-offset trajectories from panel B, time-aligned to the offset of the sixth symbol, where each trace begins at its corresponding endpoint in panel C.
\textbf{(E)}: Relative phase vectors at the start ($\tilde{\bm{\psi}}_6$) and end ($\tilde{\bm{\psi}}_{\text{end}}$) of panel D, referenced to the shortest trial ($\ell_6 = 10$; Eq.~\ref{phase_vectors}), show close agreement across durations.
\textbf{(F)}: Distribution of phase retention (Eq.~\ref{phase_dispersion}) as a function of mode endpoint variance for the example model, pooled across all 10 categories of the sixth symbol.
\textbf{(G)}: Expected phase retention (weighted by endpoint variance, see Eq.~\ref{expected_dispersion}) across all 21 trained models. Each box plot shows the distribution across all 10 possible categories of the sixth symbol.}
\label{dur_sweep}
\end{figure}

\begin{figure}[p]
\centering
\includegraphics[page=22, width=\textwidth]{figures/DMDmodes/category_sweep/stim_dmdc_mode_3D_per_dur_pos7_dur010_delay_embed_projected_alltrials.pdf}
\includegraphics[page=1, width=\textwidth]{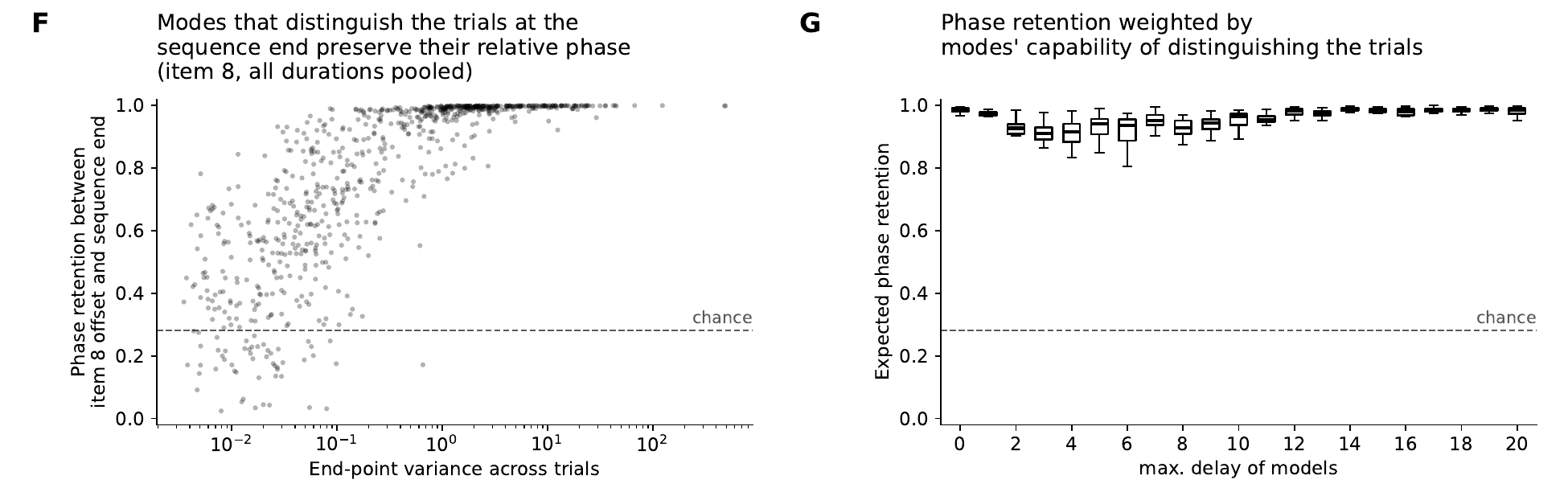}
\captionsetup{font=small}
\caption{\textbf{Encoding of symbol category.}
\textbf{(A)}: Category-sweep protocol: fixed durations, the category of the eighth symbol varies across ten candidates ($0$--$9$).
\textbf{(B)}: 3D trajectories of a representative oscillatory mode, together with their real-part. The highlighted segment marks the divergence caused by varied categories.
\textbf{(C)}: Complex-plane view of the highlighted segment in panel B. Starting from the same onset state, each category traces an arc with distinct centers and lands in distinct locations (panel D left).
\textbf{(D)}: Comparing states at the eighth symbol's offset and at sequence end (open circles: if the dynamics were perfectly linear). The shape of the constellation is approximately preserved through the end of the sequence.
\textbf{(E)}: Phase of each category relative to their centroid (aligned to category $0$). Open circles are evaluated at the eighth symbol's offset, and solid circles, at sequence end.
\textbf{(F)}: Distribution of phase retention (Eq.~\ref{phase_dispersion}) as a function of sequence-end variance for the example model, pooled across all durations of the eighth symbol.
\textbf{(G)}: Expected phase retention (Eq.~\ref{expected_dispersion}) across all 21 trained models. Each box plot shows the distribution across all durations of the eighth symbol. }
\label{cat_sweep}
\end{figure}

\paragraph*{Isolating features} Because the overall model is nonlinear, direct analysis is challenging. We thus locally approximated the dynamics during key segments of the task \citep{linderman2017recurrent}. Specifically, we constructed families of input sequences that differ from a reference sequence along a single dimension. In a duration-sweeping family, the duration of one symbol varies from 10 to 30 steps while everything else is fixed (Fig.~\ref{dur_sweep}A). In a category-sweeping family, the category of one symbol varies over all ten categories at fixed durations (Fig.~\ref{cat_sweep}A). This design decouples timing from identity.

\paragraph*{Within a family and task epoch, the dynamics are approximately linear} 
For each family (duration, category) and each task epoch (stimulus, retention, recall), the state trajectories were well described by a linear time-invariant (LTI) system. Specifically, the network as a whole is then approximated by a switching linear system, one per input family per epoch:
\begin{equation}
\bm{x}[k+1] = 
\bm{A} \bm{x}[k] + \bm{B} \bm{u}[k],
\label{LTI}
\end{equation}
where the RNN states are $\bm{x}[k]$, with input $\bm{u}[k]$ at time $k$.  To analyze this approximation, we construct a low-rank eigenvalue decomposition $\bm{A} = \bm{\Phi} \, \bm{\Lambda} \,\bm{\Phi}^{\dagger}$
\begin{equation}
\bm{z}[k+1] = 
\bm{\Lambda}\bm{z}[k] + \bm{\Phi}^{\dagger}\bm{B} \bm{u}[k] , \quad \bm{z}[k] = \bm{\Phi}^{\dagger} \bm{x}[k].
\label{LTIeigen}
\end{equation}
Here, $\bm{z}$ is a complex-valued projection of the state along the eigenvectors specified in $\bm{\Phi}$, and $\bm{\Lambda} = \text{diag}(\lambda_m)$ holds the eigenvalues $\lambda_m = r_m e^{i\theta_m}$, where $m = {1, \cdots, 80}$. Each dimension of $\bm{z}$ defines a mode that evolves independently, rotating at frequency $\theta_m/2\pi$ and scaling by a factor $r_m$ per time-step. The pseudo-inverse $\bm{\Phi}^{\dagger}$ thus acts as a change of basis that decomposes $\bm{x}[k]$ into underlying oscillatory components $\bm{z}[k]$. This sort of generalized regression onto an oscillatory basis is commonly known as Dynamic Mode Decomposition (DMD) \citep{Schmid2010, Kutz2016, Proctor2016} (see Methods for details).

We tested the quality of the linear approximation with a state-injection experiment. At the end of the stimulus and retention epochs, we replaced the network state with its linear reconstruction, let the network continue, and compared recall with that of the unperturbed network. For the recall epoch, we read the outputs directly from the reconstructed trajectory. Recall accuracy was $0.969 \pm 0.034$ (mean $\pm$ std), and the range was $[0.765, 1.000]$ (Appendix~\ref{DMDaccuracy}). The linear description is therefore succifient to capture the dynamics and representation needed for stimulus recall.

\begin{figure}[t]
\centering
\includegraphics[width=0.8\textwidth]{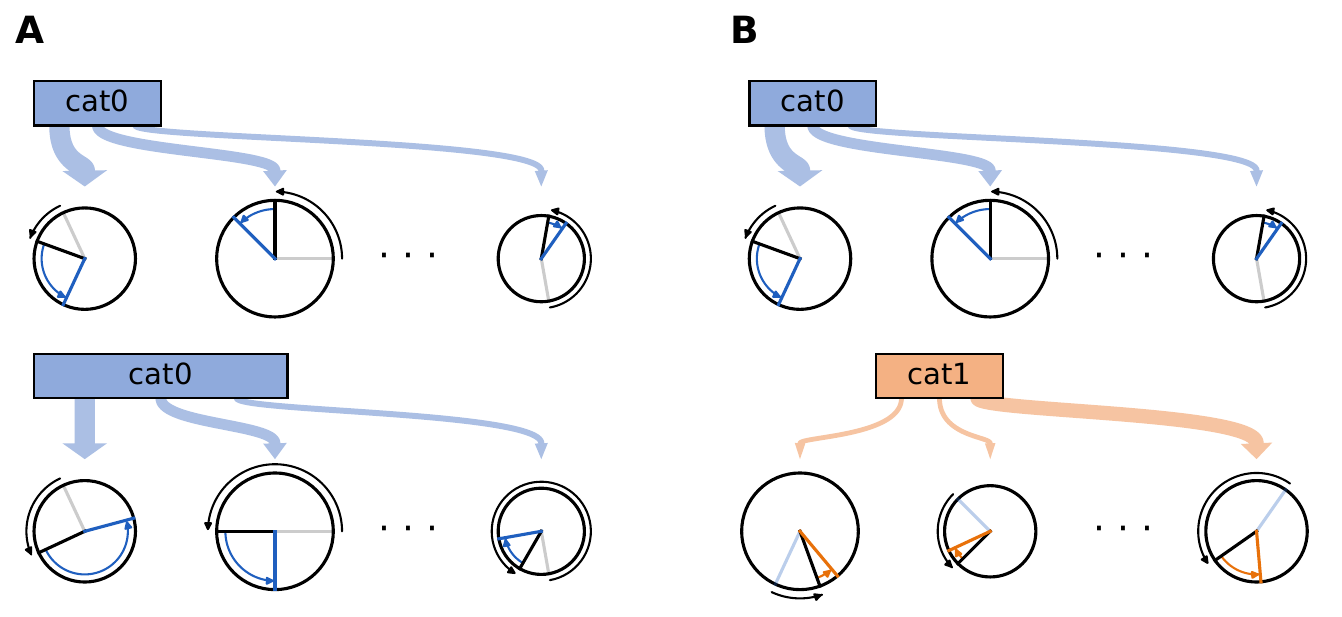}
\caption{\textbf{Writing inputs into rotating eigenmodes.} Each dial is one eigenmode. Black arc: intrinsic phase advance $\ell\theta_m$. Colored arc: input-driven phase advance. Arrow width: drive strength. Dial size: magnitude. \textbf{(A)}: Different presentation time of category 0 rotates each dial proportionally. \textbf{(B)}: A subsequent presentation of category 1, starting from the phases left by cat0 (faded blue hands)}
\label{phase_meter}
\end{figure}

\paragraph*{Holding an item rotates the state about a fixed point set by its input} Equation~\ref{LTIeigen} gives a compact picture of how each item in the sequence impinges on the oscillatory modes. While item $j$ is held for $\ell_j$ steps, its input is constant, with per-step drive $\bm{\beta}_j = \bm{\Phi}^{\dagger}\bm{B}\bm{u}_j$. The state then rotates about the fixed point, $\bm{z}^*_j = (\bm{I}-\bm{\Lambda})^{-1}\bm{\beta}_j$ (see Appendix~\ref{app::modeldynamics} for details):
\begin{equation}
\left(\bm{z}[t_j+\ell_j] - \bm{z}^*_j \right) = \bm{\Lambda}^{\ell_j}\left(\bm{z}[t_j]-\bm{z}^*_j\right)
\label{eq:hold}
\end{equation}
where $t_j$ is the onset of item $j$. In each mode, the state turns by an angle $\ell_j\,\theta_m$, while its distance from that point scales by $r_m^{\ell_j}$. The category of the item determines the center of this rotation, and its duration determines how far the rotation proceeds. Composing Eq.~\ref{eq:hold} across the sequence gives the state at stimulus offset, time $T$:
\begin{equation}
  \bm{z}[T] = \bm{\Lambda}^{T}\bm{z}[0] + \sum_j \bm{\Lambda}^{T_j}\,\bm{G}_j\,\bm{\beta}_j,
  \quad
  \bm{G}_j = \sum_{k=0}^{\ell_j-1}\bm{\Lambda}^{k}
  \label{eq:superposition}
\end{equation}
where $T_j = T - t_j - \ell_j$ is the time from the end of item $j$ to stimulus offset. The overall idea is schematized in Fig.~\ref{phase_meter}.  In essence, the category determines which modes are impinged upon, while the duration and order determine the phase advance (or lag) that ensues. We studied our trained models to establish that this mechanism in fact occurs.

\paragraph*{Duration is encoded as phase}
We presented the category sequence with fixed durations for all symbols except the sixth, whose duration varied from 10 to 30 steps (Fig.~\ref{dur_sweep}A). Thus, trajectories $z[k]$ overlap until that item ends, after which they progressively fan out, phase-shifted in order of duration (Fig.~\ref{dur_sweep}B). This shift coincides with Eq.~\ref{eq:hold}, i.e., the longer the symbol is held, the further the mode rotated around the fixed point $z_6^*$ before the next symbol (Fig.~\ref{dur_sweep}C). Because subsequent symbols are identical across trials and drive all trajectories identically (Fig.~\ref{dur_sweep}D), the phase differences established at the sixth symbol's offset persist to the end of the sequence (Fig.~\ref{dur_sweep}E).

The extent of encoding varies across modes. At issue is the extent to which stimuli of varying duration are separated in both ampltitude and phase. We quantified modes by their variance at the end of the stimulus period. We found that modes with high variance (i.e., that well-encode the duration), also exhibited high phase retention (Fig.~\ref{dur_sweep}F). This means that any induced phase differences attributable to duration are preserved through subsequent items, resulting decodable distinctions at the end of the stimulus period. This relationship is consistent across all trained models (Fig.~\ref{dur_sweep}G).

\paragraph*{Category is also encoded as phase}
Keeping all durations fixed, we varied the category of the eighth symbol (Fig.~\ref{cat_sweep}A,B). Each category traced an arc of distinct size and orientation over the same duration (Fig.~\ref{cat_sweep}C), as predicted by Eq.~\ref{eq:hold}. At the eighth symbol's offset, the ten categories formed a constellation of isolated points in the complex plane. Like in the case of duration sweep above, this constellation approximately preserved its shape through the end of the sequence (Fig.~\ref{cat_sweep}D). Evaluating each category's phase relative to the across-category centroid at each time slice (see Methods), this preserved geometry ensures that the relative phase vector largely persists to the sequence offset (Fig.~\ref{cat_sweep}E). As in the duration sweep, phase preservation varies across modes: pooling across durations of the eighth symbol, modes with large sequence-end variance exhibit high phase retention (Fig.~\ref{cat_sweep}F), across all models (Fig.~\ref{cat_sweep}G).

\begin{figure}
\centering
\includegraphics[page=1, width=0.49\textwidth]{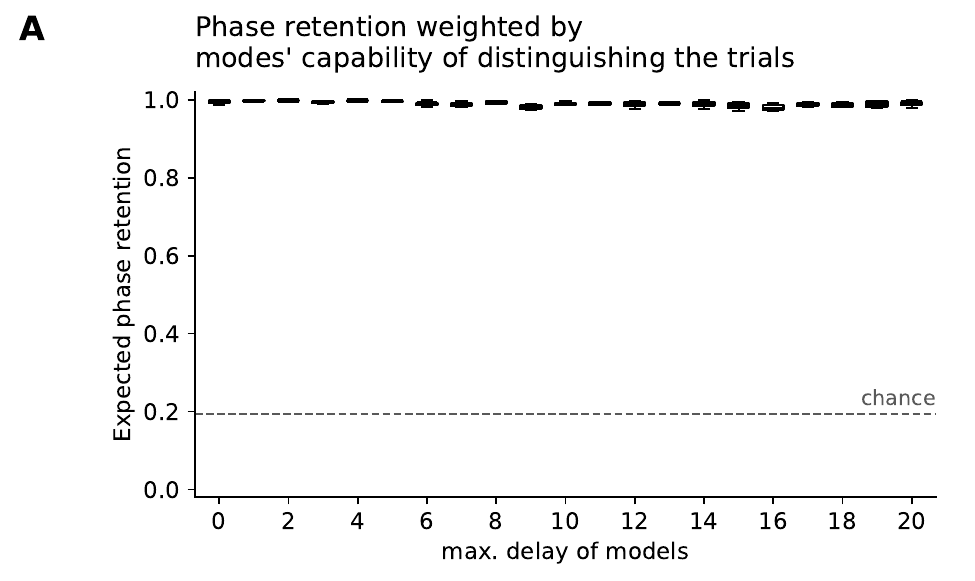}
\includegraphics[page=1, width=0.49\textwidth]{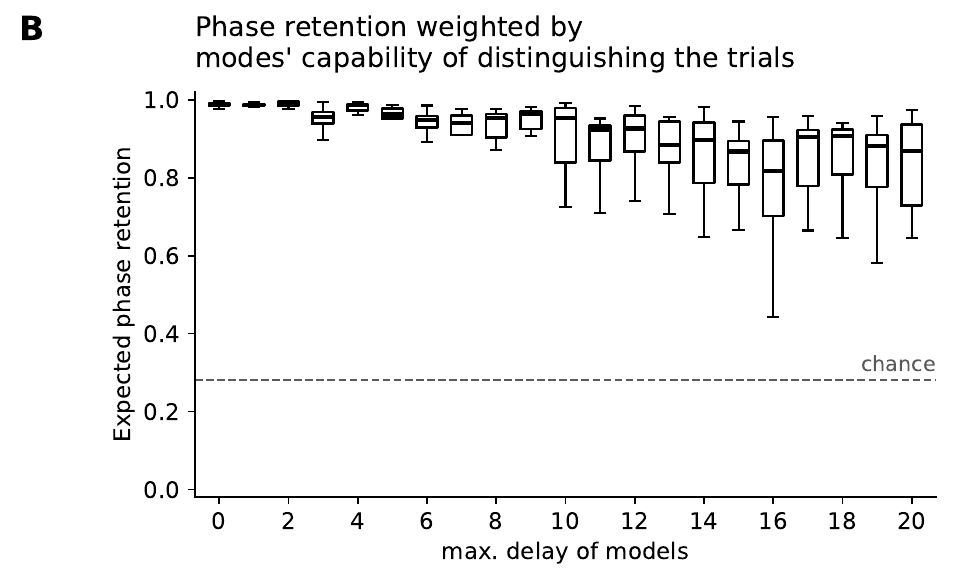}
\caption{\textbf{Phase preservation during the retention epoch.}
\textbf{(A)}: Expected phase retention between the onset and offset of the retention epoch for the duration sweep (sixth symbol) across all 21 trained models. Each box plot shows the distribution across all 10 categories of the sixth symbol.
\textbf{(B)}: Same as A, but for the category sweep (eighth symbol), with each box plot showing the distribution across all durations of the eighth symbol. Dashed lines indicate chance level.}
\label{dur_n_cat_sweep_delay}
\end{figure}

\paragraph*{Retention preserves relative phases}
The analyses above confirm that the phase arrangement written at a varied symbol's offset survives to the end of the sequence. Because the network's dynamics are Markovian (Appendix~\ref{app::repara}), the retention epoch must likewise preserve this phase organization if it is to eventually support recall. We note that the retention dynamics are autonomous, and each linear oscillatory mode rotates and scales all trials identically, leaving their relative phase differences intact. Consistently, expected phase retention between retention onset and offset (see Methods) remains high across all 21 trained models for both the duration sweep (Fig.~\ref{dur_n_cat_sweep_delay}A) and the category sweep (Fig.~\ref{dur_n_cat_sweep_delay}B).

\begin{figure}
\centering
\begin{minipage}[c]{0.82\textwidth}
    \includegraphics[page=1, width=\textwidth]{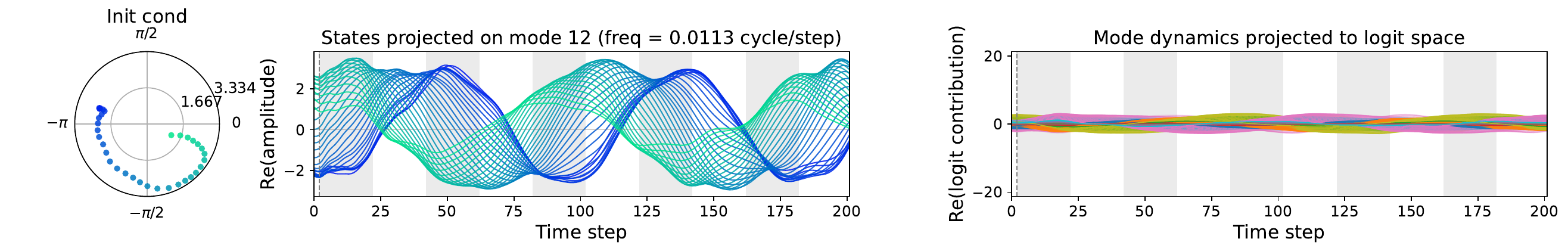}\\
    \includegraphics[page=2, width=\textwidth]{figures/DMDmodes/delay_sweep/delay_sweep.pdf}\\
    \includegraphics[page=3, width=\textwidth]{figures/DMDmodes/delay_sweep/delay_sweep.pdf}
\end{minipage}%
\hfill
\begin{minipage}[c]{0.17\textwidth}
    \includegraphics[page=1, width=\textwidth]{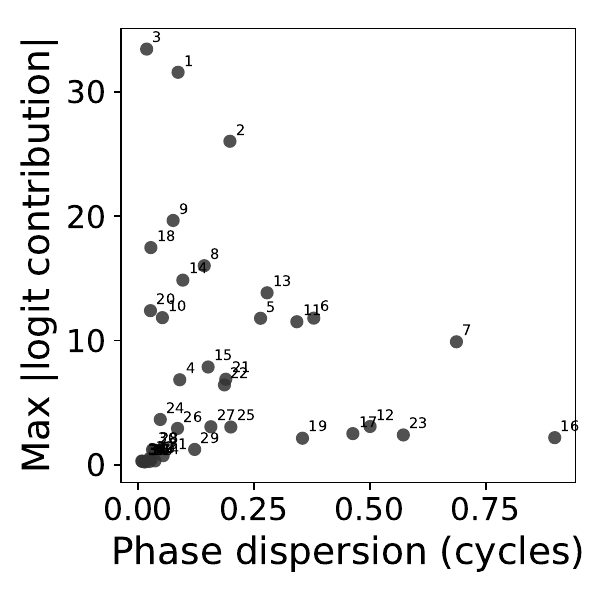}
    \includegraphics[page=1, width=\textwidth]
    {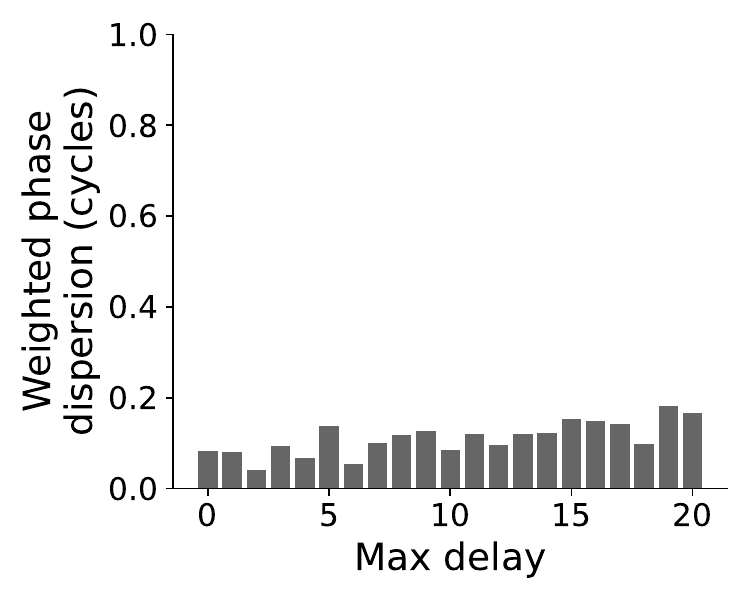}
\end{minipage}
\caption{\textbf{Recall-epoch modes separate cue-timing sensitivity into the output-null and output-potent space.}
\textbf{(Left, rows 1--2)}: Two representative recall-epoch modes with high (mode 12, top) and low (mode 18, bottom) sensitivity to retention duration (240--400 steps).
\textbf{(Col 1)}: Initial conditions $\bm{z}[k_0]$ at the last time step before go-cue onset, colored by retention duration.
\textbf{(Col 2)}: Mode trajectories during recall across retention durations.
\textbf{(Col 3)}: Mode dynamics projected onto logit space (color: output dimension; opacity: retention duration). Mode 12 contributes negligibly to the logits, whereas mode 18 contributes significantly. 
\textbf{(Top right)}: Maximum absolute logit contribution versus phase dispersion across retention durations for all modes in the example model.
\textbf{(Bottom right)}: Phase dispersion weighted by maximum logit contribution across all 21 trained models.}
\label{delay_sweep}
\end{figure}

\paragraph*{Output is insensitive to variable memory retention duration}
A key mechanistic question pertains to how recall remains reliable in the face of variable memory retention lengths, since such variability would lead to a spread of phases at recall onset. To understand this, we presented the same sequence on every trial while varying the retention length from 240 to 400 steps (Fig.~\ref{delay_sweep}). We found that those modes that were sensitive to this variation were largely in the nullspace of the output projection \citep{kaufman2014}. In other words, while certain modes displayed phase spread associated with varying retention (e.g., Fig.~\ref{delay_sweep} top row), these contributed negligibly to output logits, in contrast to modes that had retention-invariant phases (e.g., Fig.~\ref{delay_sweep}). Across all modes, large logit contributions were concentrated across such modes (Fig.~\ref{delay_sweep}, top right). Weighting each mode's phase dispersion by its maximum logit contribution confirms that output-potent phase dispersion remains consistently low across all 21 trained models (Fig.~\ref{delay_sweep}, bottom right).

\clearpage
\subsection*{Oscillations enhance robustness}

Finally, we analyzed why an oscillatory coding mechanism such as the above might be favored in this setting.

\paragraph*{A common mechanism for coding duration, category, and order}
To clarify the mechanistic underpinning of the trained model, it is useful to recognize that the trajectory through retention and recall depends only on the state at stimulus offset. In other words, two sequences will never be more decodable than they are at the time of stimulus offset, and the operative quantity is the separation between competing representations relative to noise.
Equations~\ref{eq:sep-duration}-\ref{eq:sep-swap} give this separation, $\Delta\bm{z}$, induced by a change of duration, category and order (see Appendix~\ref{app::sep} for detailed derivations):
\begin{alignat}{3}
&\mathrlap{\hspace{-9em}\text{Duration of item } j \text{ lengthened by } \Delta\ell:} \notag\\
&\qquad 
&\Delta\bm{z} ={}&
  &\left(\bm{\Lambda}^{T_j + \ell_j +\Delta\ell}-\bm{\Lambda}^{T_j + \ell_j}\right) 
  &\left(\bm{z}[t_j]-\bm{z}^*_j\right)
\label{eq:sep-duration} \\
&\mathrlap{\hspace{-9em}\text{Category of item } j:} \notag\\
&\qquad 
&\Delta\bm{z} ={}&
  &\bm{\Lambda}^{T_j} \, 
  &\left(\bm{G}_j\,\Delta\bm{\beta}_j \right) 
\label{eq:sep-category}\\
&\mathrlap{\hspace{-9em}\text{Swap categories of items } p \text{ and } j \text{ (order of symbols)}:} \notag\\
&\qquad 
&\Delta\bm{z} ={}&
  &\underbrace{\phantom{\left(\bm{\Lambda}^{T_j + \ell_j +\Delta\ell}-\bm{\Lambda}^{T_j + \ell_j}\right)}%
     \mathllap{\left(\bm{\Lambda}^{T_j + \Delta T}-\bm{\Lambda}^{T_j}\right)}}_{\text{propagator}} \, 
  &\underbrace{\mathrlap{\left(-\bm{G}_j\,\Delta\bm{\beta}_j \right)}%
     \phantom{\left(\bm{z}[t_j]-\bm{z}^*_j\right)}}_{\text{displacement}}
\label{eq:sep-swap}
\end{alignat}
where $\Delta T = T_p - T_j$ and $\Delta \bm{\beta}_j = \left( \bm{I} - \bm{\Lambda}\right)\Delta \bm{z}^*_j$ (a change of categories is equivalent to a change of fixed points). In Eq.~\ref{eq:sep-swap}, the two items have equal duration $\ell$ and exchange categories, as in telling `ABCD' and `ACBD' apart.

Each of Eqs.~\ref{eq:sep-duration}--\ref{eq:sep-swap} is a product of a propagator term and a displacement term. When two sequences differ in timing, as in duration (Eq.~\ref{eq:sep-duration}) or order (Eq.~\ref{eq:sep-swap}), the propagator term is a difference of the form $\bm{\Lambda}^a-\bm{\Lambda}^b$. Such a term captures evolution of the difference over the time from stimulus offset. For the category swap case (Eqs.~\ref{eq:sep-category} and~\ref{eq:sep-swap}), the difference $\Delta\bm{\beta}$ enters the displacement term. In oscillatory modes, the two terms act as one rotational code: the displacement sets `what' is rotated, and the propagator sets `for how long' it is rotated.

\paragraph*{Properties of contribution per mode to swap separation}
Separating distinct input ordering is central to the sequential nature of the task. We examine the sequence-end separation produced by the elementary case of swapping two items $p$ and $j$. Because $\bm{\Lambda}$ is diagonal, the modes contribute independently:
\begin{equation}
\|\Delta\bm{z}\|^2 = \sum_m f(\lambda_m)\,\left|\Delta\beta_{j,m}\right|^2
\label{eq:sep-norm}
\end{equation}
where the gain per mode is defined as (Appendix~\ref{app::maxsep}):
\begin{equation}
f(\lambda) = \left|g(\lambda) \right|^2 = 
\left|\sum_{k=0}^{\ell-1}\lambda^{T_p +k} - \sum_{k=0}^{\ell-1}\lambda^{T_j +k} \right|^2
\label{eq:mode-gain}
\end{equation}
Since $T_p, T_j \in \mathbb{Z}_{\ge0}$, $T_p - T_j \ge \ell$, and $\ell \in \mathbb{Z}_{\ge10}$, $g(\lambda)$ is a polynomial of $\lambda$ with real coefficients, making $g(\lambda)$ holomorphic everywhere on $\mathbb{C}$.

\paragraph*{Sustained oscillations maximize swap separation}
Define the optimal non-oscillatory mode ($\theta = 0$) as $(r^*, 0)$ in polar form ($\lambda = r e^{i\theta}$), and
\begin{equation}
r^* = \arg\max_{r \in [0,1]} f(r,0)
\label{optimal_real}
\end{equation}
where $f(\lambda) \equiv f(r,\theta)$. Since $f(1,0) = 0$ while $f(r,0) > 0$ on $(0,1)$, we have $r^* < 1$.

Because $g(\lambda)$ is non-constant and holomorphic on $\mathbb{C}$, the Maximum Modulus Principle \cite[Theorem 10.24]{rudin1987} implies that $|g(\lambda)|$, and hence $f(\lambda) = |g(\lambda)|^2$, has no local maximum in the interior $|\lambda| < 1$. There are two consequences of this prior theory for our model. 

First, no non-oscillatory mode can be optimal. Every sufficiently small neighborhood of $(r^*,0)$ in $|\lambda| < 1$ contains a point with $f(r,\theta) > f(r^*,0)$. Since no point on  $r\in[0,1], \theta=0$ can exceed $f(r^*,0)$ by Eq.~\ref{optimal_real}, that point must be complex ($\theta \neq 0$), and the mode defined by such an eigenvalue is oscillatory. Note that on a circle of radius $r$, the preferred angular velocity $\theta^*$ depends on $(\Delta T, \ell)$. Hence, a model adapted across combinations of these two factors requires a bank of frequencies.

Second, the optimal stable mode is a sustained oscillation. Since $f$ is continuous on the compact unit disk $|\lambda| \le 1$ and has no interior local maximum, its maximum on the disk must lie on the boundary $|\lambda| = 1$. Because $f(1,0) = 0$, the maximum over all stable modes is achieved strictly by non-decaying oscillatory modes ($\theta \neq 0$). 

\section*{Discussion}

This study addresses a key question in theoretical neuroscience, the functional role of neural oscillatory dynamics.
Our results show that in trained network models, emergent oscillations scaffold ordinal, combinatorial, and temporal generalization for sequential memory. In this oscillatory coding mechanism, symbol category sets the input-driven fixed point around which neural activity rotates, while order and duration are encoded in the resulting phases.

Our analysis of the local dynamics explains why oscillatory dynamics are preferred. Oscillatory modes increase the separation between the states that different sequences produce, leaving a larger margin against noise. The analysis further predicts that separation is maximized by a bank of sustained oscillatory modes spanning different frequencies ($|\lambda| = 1$, $\theta \neq 0$).
The ease with which our models are able to find and use an oscillatory mechanism in the service of sequential memory, a core cognitive function, may explain, in part, the prevalence of oscillatory dynamics in actual brains during similar tasks.

\paragraph*{Contrasting sequential vs. single-item memory}

It is useful to place our analyses relative to what would occur in the case of a single-item memory task. We note that such a scenario is, in fact a limiting case of the setup we consider here. 
In a single-item memory task ($j = 1$), there is only category and duration to encode. Of note, if the only dimension we were concerned with was category (e.g., of item $j$), then (Eq.~\ref{eq:sep-category}) gives
\begin{equation}
\|\Delta\bm{z}\|_{\text{cat}}^2 = \sum_m f_{\text{cat}}(\lambda_m)\,\left|\Delta\beta_{j,m}\right|^2
\qquad 
f_{\text{cat}}(\lambda) = \Bigl|\sum_{k=0}^{\ell-1}\lambda^{T_j+k}\Bigr|^2
\label{eq:gain-category}
\end{equation}
For stable modes $|\lambda| \le 1$, the triangle inequality gives $f_{\text{cat}}(\lambda) \le \ell^2$, which is maximized at $\lambda = 1$.  Thus, a single item's category is best held by a non-decaying, non-oscillatory mode. 

Lengthening a single item $j$ by $\Delta\ell$ (Eq.~\ref{eq:sep-duration}) gives $\|\Delta\bm{z}\|_{\text{dur}}^2 = \sum_m |\Delta z_m|^2$, where each mode decomposes into two terms (Appendix~\ref{app::maxsep}):
\begin{equation}
\Delta z_m = \lambda_m^{T_j+\ell_j} \left[ \left(\lambda_m^{\Delta\ell}-1\right)z_m[t_j]
+\sum_{k=0}^{\Delta\ell-1}\lambda_m^{k}\beta_{j,m} \right]
\label{eq:gain-duration}
\end{equation}
Since Eq.~\ref{eq:gain-duration} has an extra term of $z_m[t_j]$ compared to Equations~\ref{eq:sep-norm} and~\ref{eq:gain-category}, we have to consider two cases, respectively. First, when $z_m[t_j] \to 0$, the first term vanishes and the triangle inequality gives $|\Delta z_m| \le \Delta\ell\,|\beta_{j,m}|$ for $|\lambda_m| \le 1$, maximized at $\lambda = 1$ for $\Delta\ell \ge 2$ (when $\Delta\ell = 1$, all $|\lambda|=1$ tie). Thus, a single item's duration is also best held by a non-decaying, non-oscillatory mode, if the $|z_n[t_j]|$ is small. 

On the other hand, when $|z_m[t_j]| > 2\Delta\ell\,|\beta_{j,m}|$, the two-sided triangle inequality yields (Appendix~\ref{app::maxsep})
\begin{equation}
|\Delta z_m(r)| \le |z_m[t_j]| + \Delta\ell\,|\beta_{j,m}| 
< 2|z_m[t_j]| - \Delta\ell\,|\beta_{j,m}| \le |\Delta z_m({\lambda^*})|
\label{eq:duration-bound}
\end{equation}
for every real-valued $r \in [0,1]$ and ${\lambda^*} = e^{i\pi/\Delta\ell}$ for $\Delta\ell \ge 2$ (when $\Delta\ell = 1$, ${\lambda^*} = -1$), so there is at least one oscillatory mode that strictly outperforms all non-oscillatory ones when $|z_m[t_j]|$ is large.

Thus, whether oscillations confer any advantage for single-item memory depends on the magnitude of the initial condition $|z_m[t_j]|$ ($t_j = 0$ when $j\in\{1\}$). For networks initialized at or near zero, pure integration ($\lambda = 1$) is optimal for endpoint separation, which is consistent with the absence of oscillations in RNNs trained on single-item working memory (e.g., delayed match-to-sample). It is only when we consider sequence item swapping and large initial conditions that the advantage of oscillations is shown, and hence why they may be favored as a mechanism in our study.


\paragraph*{Why learned oscillations are weakly damped rather than strictly sustained}
Although maximizing sequence-end separation predicts modes on the unit circle ($|\lambda| = 1$), learned oscillatory modes in trained networks are typically weakly damped, i.e., most eigenvalues are close to the unit circle ($r > 0.95$). Over hundreds of time steps this small departure from unity produces substantial amplitude decay. This difference can be explained by the distinction between training the network for overall task performance rather than sequence-end separation directly. While state separation aligns with behavioral accuracy (distinct sequences must remain distinguishable above noise), the two objectives are not identical. Once separation exceeds the margin required for reliable readout, pushing $r$ all the way to $1$ yields diminishing returns in task loss. 

Our separation equations nevertheless predict that learned eigenvalues should be driven progressively closer to $r = 1$ as task demands scale up. First, because swap separation scales as $\sum_m f(\lambda_m)|\Delta\beta_{j,m}|^2$, increasing the number of categories (or vocabulary size) at fixed network dimensionality crowds category representations together and shrinks the minimum pairwise displacement $\|\Delta\bm{\beta}_j\|^2$. Compensating to stay above the noise requires larger mode gains $f(\lambda_m)$, pushing $r$ toward $1$. Second, both swap and category gains carry an explicit exponential decay factor $r^{2T_j}$ (Eqs.~\ref{eq:mode-gain} and~\ref{eq:gain-category}), so lengthening the sequence by adding more items attenuates early items unless $1 - r$ shrinks inversely with sequence duration ($1 - r = \mathcal{O}(1/T_{\max})$). 
Thus, weakly damped modes ($r < 1$) may be sufficient for tasks with modest vocabulary and length, whereas scaling up vocabulary size and sequence length should push the learned modes asymptotically onto the unit circle.

\paragraph*{Linearity in the analysis paradigm}
Relying on switching LTI analysis does not imply that the trained networks are linear: for example, transitions between regimes are nonlinear. Empirically, a single linear system fits acceptably when one or two sequence positions vary jointly, but degrades with three or more even though the network still recalls those combinations. The linear approximation therefore characterizes local encoding around a reference sequence rather than a global combinatorial code. 
Moreover, because our theory covers only dynamics captured by a switching LTI model, it cannot rule out nonlinear networks outside this description achieving the same generalization without oscillations. How nonlinearity composes the global combinatorial code across regimes, and whether strongly nonlinear circuits can bypass oscillations altogether, remains an open question.

\subsection*{Delays and trainability} 
An interesting side observation in our study is the impact of delayed synaptic transmission on trainability of the model. 
Delayed networks were easier to train than non-delayed networks and reached higher recall accuracy (Fig.~\ref{generalize}). Without delays, networks learned the task only when trained with the Muon optimizer \citep{muon}, reaching about 90\% accuracy, and failed with AdamW \citep{adamw}. With delays, networks learned the task under both optimizers and exceeded 97\% accuracy. Every network that learned the task showed oscillations during retention (n = N). We therefore hypothesize that transmission delays make oscillatory solutions easier for gradient descent to find.

\section*{Methods}

\subsection*{Models}

We consider two variants of a discrete-time leaky Recurrent Neural Network (RNN): a standard architecture and a delayed architecture featuring heterogeneous transmission delays, an addition motivated by the ubiquity of signal delays in biological neural circuits. It is widely understood that delays in network models in this form can encourage oscillations \citep{delay}, though this relationship is neither necessary nor sufficient. Thus, by introducing delays we provide a substrate for oscillations, without imposing them \textit{a priori}. Both variants share an identical parameterization governed by:

\begin{equation}
\begin{aligned}
\bm{x}[k+1] =& \ (1-\alpha)\ \bm{x}[k] + 
\alpha \, \tanh \left( \sum_{j=1}^{N} W_{\text{rec}, ij}\ x_j[k-d_{ij}] + \bm{W}_{\text{in}} \bm{u}[k] + \bm{b} \right) \\
\bm{y}[k] =& \ \mathrm{softmax} \left( \bm{W}_{\text{out}} \bm{x}[k] + \bm{b}_{\text{out}} \right)
& \forall \ k = 0, 1, 2, \cdots 
\end{aligned}
\label{RNN}
\end{equation}
where $\bm{x}[k] \in \mathbb{R}^N$ represents the state of $N$ computational units, $\bm{u}[k] \in \mathbb{R}^L$ is the task input, $\bm{y}[k]$ is the linear readout output, and $\alpha \ll 1$ sets the discretization timescale (in this work, $\alpha$ is set to 0.2). The $N$ computational units can be neuronal activity variables such as firing rates or membrane potentials, where each state may correspond to an effective neural population or computational unit rather than a single biological neuron. 

The transmission delay $d_{ij}$ from unit $j$ to unit $i$ is sampled uniformly from $\{0, 1, \dots, d_{\max}\}$. Setting $d_{\max} = 0$ corresponds to a standard RNN with instantaneous coupling, whereas $d_{\max} > 0$ yields a delayed RNN with heterogeneous coupling, evaluated across $d_{\max} \in \{1, 2,  \cdots, 20\}$ with $d_{\max} = 20$ as the primary case. Input projections ($\bm{W}_{\text{in}}, \bm{b}$) and readouts ($\bm{W}_{\text{out}}, \bm{b}_{\text{out}}$) are delay-agnostic. All network parameters ($\bm{W}_{\text{rec}}, \bm{W}_{\text{in}}, \bm{W}_{\text{out}}, \bm{b}, \bm{b}_{\text{out}}$) are optimized simultaneously using gradient descent to minimize recall error (see Method for training details).

\subsection*{Training details}
\label{app::traindetail}
We only supervised the last 80\% of each item's recall window. For example, if a symbol should be recalled for 10 time steps, the model achieves 100\% accuracy as long as the model outputs correctly in the third to tenth time steps. 

The training set contained 40,000 sequences and the test set 100,000 sequences. Training was stopped early when accuracy on a validation set of 1,000 sequences had not improved for 20 consecutive epochs. 

Networks were trained with a curriculum over the retention period. When the recurrent weights $\bm{W}_{\text{rec}}$ were optimized with Muon \citep{muon}, networks were first trained with retention periods of 60--100 time steps, which were then doubled, tripled, and quadrupled, up to 240--400 time steps. Oscillations were present at every stage of the curriculum. The longer retention periods serve to lengthen the data available for spectral analysis. When the networks were optimized with AdamW \citep{adamw}, this curriculum was preceded by one over sequence length: at the initial retention length, networks were trained successively on sequences of 4, 5, 6, 7, 8, and 10 symbols before the retention length was extended.

\subsection*{Phase dispersion and sequence-end spread}
For each mode $m$, let $\bm{z}[t_j + \ell_j]$ and $\bm{z}[T]$ denote the complex states across trials at the offset of the varied symbol $j$ and at the sequence offset, respectively. In the duration sweep ($\ell_j \in \{10, \dots, 30\}$), their phases relative to the corresponding fixed points $\bm{z}_j^*$ and $\bm{z}_{10}^*$, aligned to the shortest trial ($\ell_j = 10$, index $1$), are $\tilde{\bm{\psi}}_j$ and $\tilde{\bm{\psi}}_{\text{end}}$, respectively (Eq.~\ref{phase_vectors}). They are the values shown in Fig.~\ref{dur_sweep}E.
\begin{equation}
\begin{aligned}
\tilde{\bm{\psi}}_j &= \bm{\psi}_j - \psi_{j,1} &\quad \bm{\psi}_j &= \arg(\bm{z}[t_j + \ell_j] - \bm{z}_j^*)\\
\tilde{\bm{\psi}}_{\text{end}} &= \bm{\psi}_{\text{end}} - \psi_{\text{end},1} &\quad \bm{\psi}_{\text{end}} &= \arg(\bm{z}[T] - \bm{z}_{10}^*)
\end{aligned}
\label{phase_vectors}
\end{equation}
In the category sweep (categories $0, \dots, 9$), the fixed points $\bm{z}_j^*$ and $\bm{z}_{10}^*$ are replaced by the across-category centroids $\text{Mean}(\bm{z}[t_j + \ell_j])$ and $\text{Mean}(\bm{z}[T])$, and phases are aligned to category $0$ (index $1$) (Fig.~\ref{cat_sweep}D\&E). In both sweeps, phase retention is 1 subtracted by the circular variance of the phase difference across trials (Fig.~\ref{dur_sweep}F ) and Fig.~\ref{cat_sweep}F :
\begin{equation}
\text{Retention}_m = 1-\text{Var}_m(\tilde{\bm{\psi}}_j, \tilde{\bm{\psi}}_{\text{end}}) =
\left\lvert \underset{\text{trials}}{\text{Mean}} \left(
e^{i (\tilde{\bm{\psi}}_j - \tilde{\bm{\psi}}_{\text{end}})}
\right) \right\rvert 
\label{phase_dispersion}
\end{equation}
Each mode's sequence-end spread $w_m$ is the variance of $\bm{z}[T]$ across trials. For each fixed value of the non-varied feature of symbol $j$ (each category in the duration sweep, or each duration in the category sweep), the expected phase retention across modes (Fig.~\ref{dur_sweep}G and Fig.~\ref{cat_sweep}G) is
\begin{equation}
\mathbb{E}[\text{Retention}] = \frac{\sum_m w_m \, \text{Retention}_m}{\sum_m w_m} 
\label{expected_dispersion}
\end{equation}

\subsection*{Finding a low-rank approximate of linear dynamics with dynamical mode decomposition (DMD)}
Having defined families of similar input histories, we next identify the LTI system that governs the trajectories within each family of inputs and task period. On each trial, the RNN produces a state trajectory
\begin{equation}
\bm{X} = \left( \bm{x}[0], \bm{x}[1], \cdots, \bm{x}[T-1] \right), \qquad \bm{x}[k] \in \bm{R}^N.
\end{equation}
If these trajectories are generated by an LTI system $\bm{x}[k+1] = \bm{A}\bm{x}[k] + \bm{B}\bm{u}[k]$, they can be expressed in the eigenbasis of $\bm{A}$. Using the low rank eigen decomposition $\bm{A} = \bm{\Phi}\bm{\Lambda}\bm{\Phi}^{\dagger}$ ($\bm{\Phi} \in \mathbb{C}^{N \times M}$, $\bm{\Lambda} \in \mathbb{C}^{M \times M}$, $M < N$), we factorize the evolution of the states from the initial condition (Eq.~\ref{DMD}).

\newcommand{\dmdph}{\vphantom{\begin{array}{c} \lambda_1^{T-1} \\ \lambda_2^{T-1} \\ \vdots \\ \lambda_M^{T-1} \end{array}}}
\begin{align}
\bm{X} \approx & \ \bm{\Phi} \left[ \text{diag}(\bm{z}[0])\, \bm{V}(\bm{\Lambda}) + \bm{S} \right] \nonumber \\
= &
\underbrace{
\left(
\begin{array}{cccc}\vert & \vert & & \vert \\ \bm{\phi}_1 & \bm{\phi}_2 & \cdots & \bm{\phi}_M \\ \vert & \vert & & \vert\end{array}
\right) \dmdph
}_{\text{Population Modes}} \nonumber \\
&\left[ \dmdph \right.
\underbrace{
{\setlength{\arraycolsep}{1pt}
\left(
\begin{array}{cccc}z_1[0] & & & \\ & z_2[0] & & \\ & & \ddots & \\ & & & z_M[0]\end{array}
\right)} \dmdph
}_{\text{Initial Conditions}}
\underbrace{
{\renewcommand{\arraystretch}{1.25}
\left(\begin{array}{cccc}
\lambda_1^0 & \lambda_1^1 & \cdots & \lambda_1^{T-1} \\
\lambda_2^0 & \lambda_2^1 & \cdots & \lambda_2^{T-1} \\
\vdots & \vdots & \ddots & \vdots \\
\lambda_M^0 & \lambda_M^1 & \cdots & \lambda_M^{T-1}
\end{array}\right)}
}_{\text{Temporal Modes}} 
&+ \underbrace{
\left(\begin{array}{cccc}
s_1[0] & s_1[1] & \cdots & s_1[T-1] \\
s_2[0] & s_2[1] & \cdots & s_2[T-1] \\
\vdots & \vdots & \ddots & \vdots \\
s_M[0] & s_M[1] & \cdots & s_M[T-1]
\end{array}\right)
}_{\text{Input-driven Response}}
\left. \dmdph \right]
\label{DMD}
\end{align}

Each column of $\bm{\Phi}$ measures the participation of $N$ units in each of the $M$ temporal modes. $\bm{z}[0] = \bm{\Phi}^\dagger \bm{x}[0] \in \mathbb{C}^{M}$ are the coordinates of the initial state $\bm{x}[0]$ in this eigen basis, declaring the initial phases and amplitudes of these $M$ temporal modes. 
Each row of the Vandermonde matrix $\bm{V}(\bm{\Lambda})$ describes the evolution of a temporal mode, whose frequency and growth/decay rate are determined by $\arg \lambda$ and $|\lambda|$. 
The columns of input response $\bm{S} = \left(\bm{s}[0], \ldots, \bm{s}[T-1]\right)$ collects the responses of each eigenmode to the input, following $\bm{s}[k+1] = \bm{\Lambda}\bm{s}[k] + \bm{\Phi}^{\dagger}\bm{B}\bm{u}[k]$ with $\bm{s}[0] = \bm{0}$. In input-free periods such as memory retention, $\bm{S}$ is zero. 
We identified such systems using the \texttt{PyDMD} \citep{PyDMD1, PyDMD2} numerical package. We used delay embedding to account for the delayed dependency between states (see Appendix~\ref{app::repara}).

\bibliographystyle{abbrvnat}   
\bibliography{main_ref}

\clearpage
\begin{appendices}

\input{Appendix_arxiv}

\end{appendices}

\end{document}

%% file: Appendix_arxiv.tex
\section{Theory}
\label{theory}
The following analysis depends on the premise that with the same initial condition, the model's responses to a family of similar input histories are well described by an LTI system. Because each such system captures the dynamics only within the region of state space visited by that family, our conclusions are local and do not characterize the global nonlinear dynamics of the network (e.g. how the switching across task epochs and input families happens).

\begin{table}[tbhp]
\centering
\caption{Summary of sequence and timing variables}
\label{tab:notation}
\begin{tabular}{@{}lp{9cm}@{}}
\toprule
Symbol & Definition \\
\midrule
$L$ & Total number of items in the sequence ($j = 1, \dots, L$) \\
$\ell_j$ & Duration (number of steps) for which item $j$ is held \\
$T_j$ & Number of steps from the end of item $j$ to the end of the stimulus, $\sum_{i=j+1}^{L} \ell_i$ \\
$T$ & Total duration of the stimulus, $\sum_{j=1}^{L} \ell_j$ \\
\bottomrule
\end{tabular}
\end{table}

\subsection{Modal dynamics}
\label{app::modeldynamics}
Suppose there are $L$ symbols in a sequence, and items $j=1,\dots,L$ are shown one at a time during the stimulus period. Item $j$ is held for $\ell_j$ steps with input $\bm{u}_j$, so its per-step drive in eigen basis is

\begin{equation}
\bm{\beta}_j=\bm{\Phi}^{\dagger}\bm{B}\,\bm{u}_j 
\end{equation}

The input-driven response follows $\bm{s}[k+1]=\bm{\Lambda}\bm{s}[k]+\bm{\beta}_j$ while item $j$ is on, so holding it for $\ell_j$ steps gives

\begin{equation}
\bm{s}\,\mapsto\,\bm{\Lambda}^{\ell_j}\bm{s}+\bm{\kappa}_j
\qquad \bm{\kappa}_j:=\bm{G}_j\,\bm{\beta}_j
\qquad \bm{G}_j:=\sum_{k=0}^{\ell_j-1}\bm{\Lambda}^{k}
\label{zerostateresponse}
\end{equation}
where $\bm{G}_j$ is the cumulative gain of $\bm{s}$ on the $j$-th input $\bm{\beta}_j$. 
Then the end condition of the stimulus period is

\begin{equation}
\bm{z}[T] = \bm{\Lambda}^{T}\bm{z}[0]+\bm{s}[T]
\qquad 
\bm{s}[T] = \sum_{j=1}^{L}\bm{\Lambda}^{T_j}\,\bm{\kappa}_j
\label{endcond_stim}
\end{equation}

\subsection{Sequence-end separations}
\label{app::sep}

\subsubsection{Different durations of one item}

Consider two sequences with identical item categories that differ only in the duration of the $j$-th item, with durations $\ell_j$ and $\ell_j + \Delta\ell$, respectively. In Eq.~\ref{endcond_stim}, contributions from all subsequent items ($i > j$) cancel because their timings to sequence offset are unchanged, whereas the pre-item state $\bm{z}[t_j]$ (comprising $\bm{z}[0]$ and all preceding items $i < j$) evolves for $\Delta\ell$ additional steps alongside the lengthened $j$-th item. The difference in $\bm{z}$-space at the end of their respective stimulus periods is

\begin{align}
\bm{z}'[T+\Delta\ell]-\bm{z}[T]
&= \bm{\Lambda}^{T_j}\bigl(\bm{z}'[t_j+\ell_j+\Delta\ell]-\bm{z}[t_j+\ell_j]\bigr)  \notag\\
&= \bm{\Lambda}^{T_j}\left[\left(\bm{\Lambda}^{\ell_j+\Delta\ell}\bm{z}[t_j] + \sum_{k=0}^{\ell_j+\Delta\ell-1}\bm{\Lambda}^{k}\bm{\beta}_j\right)
 - \left(\bm{\Lambda}^{\ell_j}\bm{z}[t_j] + \sum_{k=0}^{\ell_j-1}\bm{\Lambda}^{k}\bm{\beta}_j\right)\right] \notag\\
&=\bm{\Lambda}^{T_j+\ell_j} \left[ \left(\bm{\Lambda}^{\Delta\ell}-\bm{I}\right)\bm{z}[t_j]
+\sum_{k=0}^{\Delta\ell-1}\bm{\Lambda}^{k}\bm{\beta}_j \right]
\label{durationchange1}
\end{align}

Define the fixed point of $\bm{z} \mapsto \Lambda \bm{z} + \bm{\beta}_j$ as:

\begin{equation}
\bm{z}^{*}_j=(\bm{I}-\bm{\Lambda})^{-1}\bm{\beta}_j
\label{fixpoint}
\end{equation}

Rewrite the second term of Eq. \ref{durationchange1} with the formula of finite sum of geometric series and the fixed point associated with item $j$'s category

\begin{equation}
\bm{\Lambda}^{T_j+\ell_j}\sum_{k=0}^{\Delta\ell-1}\bm{\Lambda}^{k}\bm{\beta}_j
=\bm{\Lambda}^{T_j+\ell_j}\left(\bm{I}-\bm{\Lambda}^{\Delta\ell}\right)(\bm{I}-\bm{\Lambda})^{-1}\bm{\beta}_j
=-\left(\bm{\Lambda}^{T_j+\ell_j+\Delta\ell}-\bm{\Lambda}^{T_j+\ell_j}\right)\bm{z}^{*}_j 
\label{geometric}
\end{equation}

Therefore, 

\begin{equation}
\bm{z}'[T+\Delta\ell]-\bm{z}[T] 
= \left(\bm{\Lambda}^{T_j+\ell_j+\Delta\ell}-\bm{\Lambda}^{T_j+\ell_j}\right)\left(\bm{z}[t_j]-\bm{z}^{*}_j\right) 
\label{durationchange2}
\end{equation}

Note that the derivations of Eqs.~\ref{geometric} and~\ref{durationchange2} require $\bm{\Lambda}_{mm} = \lambda_m \neq 1$ for all $m$. For a mode with $\lambda_m = 1$, formula of the sum of geometric series is not applicable here, and no finite fixed point exists (when $\beta_{j,m} \neq 0$). Evaluating Eq.~\ref{durationchange1} directly and taking the limit $\lambda_m \to 1$ in Eq.~\ref{durationchange2}) both give

\begin{equation}
z_m'[T+\Delta\ell]-z_m[T]  = \Delta\ell\,\beta_{j,m}
\qquad
\lambda_m = 1
\end{equation}

\subsubsection{Different categories of one item}
\label{app::diff_cat}
Consider two sequences with the same durations but different categories in $j$-th position, with $\bm{u}_j$ and $\bm{u}'_j$, respectively. At the end of the stimuli, the difference in states comes entirely from difference in input-driven response.

\begin{equation}
\bm{z}'[T]-\bm{z}[T]
=\left(\bm{\Lambda}^{T}\bm{z}[0]+\bm{s}'[T]\right) -
\left(\bm{\Lambda}^{T}\bm{z}[0]+\bm{s}[T]\right)
= \bm{s}'[T]-\bm{s}[T]
\end{equation}

Write $\Delta\bm{u}_j=\bm{u}'_j-\bm{u}_j$. By Eq. \ref{endcond_stim}, 

\begin{equation}
\bm{z}'[T]-\bm{z}[T] = \bm{\Lambda}^{T_j} \, \Delta \bm{\kappa}_j 
\qquad \Delta\bm{\kappa}_j \coloneq \bm{G}_j \, \Delta \bm{\beta}_j
\qquad \Delta \bm{\beta}_j \coloneq \bm{\Phi}^{\dagger} \bm{B} \, \Delta\bm{u}_j 
\label{app_sep_cat}
\end{equation}

Since each category's drive satisfies $\bm{\beta}_i = (\bm{I} - \bm{\Lambda})\bm{z}^*_i$ (Eq.~\ref{fixpoint}), we have
\begin{equation}
\Delta\bm{\beta}_j = \left(\bm{I} - \bm{\Lambda}\right)\Delta\bm{z}^*_j
\qquad
\Delta\bm{z}^*_j = {\bm{z}^*_j}' - \bm{z}^*_j
\end{equation}
so a change of categories is equivalent to a change of fixed points.
Hence, the difference can be considered as

\subsubsection{Different orders of two items}
\label{app::diff_order}
Consider two sequences that differ only by swapping two equal-duration items ($\ell_p = \ell_j = \ell$) at positions $p$ and $j$ ($p < j$), exchanging their inputs $\bm{u}_p$ and $\bm{u}_j$, as in `ABCD' and `ACBD'. Since $\bm{G}_p = \bm{G}_j$ (Eq. \ref{zerostateresponse}) and all terms $i \notin \{p, j\}$ cancel in Eq.~\ref{endcond_stim}, the difference in $\bm{z}$ at the end of the stimulus period is

\begin{align}
\bm{z}'[T] - \bm{z}[T]
&= \bm{\Lambda}^{T_p}\bm{G}_p\left(\bm{\beta}_j - \bm{\beta}_p\right)
 + \bm{\Lambda}^{T_j}\bm{G}_j\left(\bm{\beta}_p - \bm{\beta}_j\right) \notag\\
&= \left(\bm{\Lambda}^{T_p} - \bm{\Lambda}^{T_j}\right)\bm{G}_j\left(\bm{\beta}_j - \bm{\beta}_p\right) \notag\\
&= \left(\bm{\Lambda}^{T_j + \Delta T} - \bm{\Lambda}^{T_j}\right)\left(-\bm{G}_j\,\Delta\bm{\beta}_j\right)
\label{sep_order}
\end{align}
where $\Delta T = T_p - T_j$ and $\Delta\bm{\beta}_j = \bm{\beta}'_j - \bm{\beta}_j = \bm{\beta}_p - \bm{\beta}_j$.

\subsection{Maximizing sequence-end separations}
\label{app::maxsep}

Decodability in subsequent task stages requires the separability of the sequence-end states induced by different input sequences (because it is Markovian). We hypothesize the optimal learned dynamics defined by $\bm{\Lambda}$ should maximize $\|\Delta\bm{z}\|^2 := \Vert\bm{z}'[T]-\bm{z}[T]\Vert^2$ or $\Vert\bm{z}'[T+\Delta\ell]-\bm{z}[T]\Vert^2$. We only consider stable modes, meaning $|\lambda_m| \le 1$. Since $\bm{\Lambda}$ is a diagonal matrix, the modes decouple and the squared norm decomposes across modes as
\begin{equation}
\|\Delta\bm{z}\|^2 = \sum_m |\Delta z_m|^2
\end{equation}

\subsubsection{Different durations of one item}
To include $\lambda_m = 1$, we derive the per-mode separation from Eq.~\ref{durationchange1} rather than the fixed-point form Eq.~\ref{durationchange2}. Because $\bm{\Lambda}$ is diagonal and $(\bm{\Lambda}^k)_{mm} = \lambda_m^k$, reading off the $m$-th mode yields
\begin{align}
\Delta z_m
&= \lambda_m^{T_j+\ell_j} \left[ \left(\lambda^{\Delta\ell}-1\right)z_m[t_j]
+\sum_{k=0}^{\Delta\ell-1}\lambda_m^{k}\beta_{j,m} \right]
\end{align}

Since $T_j \ge 0$, $\ell_j \ge 10$, and $\Delta\ell \ge 1$, applying the triangle inequality
\begin{equation}
|\Delta z_m| \leq
\left\vert \lambda_m^{T_j+\ell_j} \left(\lambda^{\Delta\ell}-1\right)z_m[t_j] \right\vert 
+ \left\vert \lambda_m^{T_j+\ell_j}\sum_{k=0}^{\Delta\ell-1}\lambda_m^{k}\beta_{j,m}\right\vert 
\label{triangle1}
\end{equation}

Consider two cases
\begin{enumerate}
\item \emph{$|z_m[t_j]|$ is small.}

Then the first term on the right-hand side of Eq.~\ref{triangle1} vanishes. Applying the triangle inequality and the constraint $|\lambda_m| \le 1$,
\begin{equation}
|\Delta z_m|
\le |\beta_{j,m}| \left\vert \sum_{k=0}^{\Delta\ell-1} \lambda_m^{T_j+\ell_j+k} \right\vert
\le |\beta_{j,m}| \sum_{k=0}^{\Delta\ell-1} \left\vert\lambda_m\right\vert^{T_j+\ell_j+k}
\le \Delta\ell\, |\beta_{j,m}| 
\label{app_sep_dur_smallz}
\end{equation}
For $\Delta\ell \ge 2$, equality holds if and only if $\lambda_m = 1$: the last inequality requires $|\lambda_m| = 1$, and equality in the triangle inequality also requires all terms in the sum point in the same direction in the complex plane. Together, $\lambda_m^{T_j+\ell_j} = \lambda_m^{T_j+\ell_j+1} = \cdots = \lambda_m^{T_j+\ell_j+\Delta\ell -1}$, which gives $\lambda_m = 1$. Hence the separation is maximized uniquely by the real mode $\lambda_m = 1$. (For $\Delta\ell = 1$, the bound is attained by every $\lambda_m$ on the unit circle.)

\item \emph{$|z_m[t_j]|$ is large.}

We show that when $|z_m[t_j]| > 2\Delta\ell\,|\beta_{j,m}|$, some complex $\lambda_m$ on the unit circle yields a strictly larger separation than every real $r \in [0,1]$. Write $\Delta z_m(\lambda)$ for the separation as a function of the eigenvalue.

For real $r \in [0,1]$, we have $|r^{T_j+\ell_j}| \le 1$, $|r^{\Delta\ell} - 1| = 1 - r^{\Delta\ell} \le 1$, and $\left\vert \sum_{k=0}^{\Delta\ell-1} r^k \right\vert \le \Delta\ell$, so the triangle inequality (Eq.~\ref{triangle1}) gives
\begin{equation}
|\Delta z_m(r)| \le |z_m[t_j]| + \Delta\ell\,|\beta_{j,m}| 
\label{lowerbound}
\end{equation}

Choose $\lambda^* = e^{i\pi/\Delta\ell}$, so that $|\lambda^*| = 1$ and ${\lambda^*}^{\Delta\ell} = -1$. Factoring out ${\lambda^*}^{T_j+\ell_j}$, which has unit modulus, and substituting ${\lambda^*}^{\Delta\ell} - 1 = -2$ in the Eq.~\ref{triangle1} give
\begin{equation}
|\Delta z_m(\lambda^*)|
= \left\vert {\lambda^*}^{T_j+\ell_j} \right\vert
  \left\vert \left({\lambda^*}^{\Delta\ell} - 1\right) z_m[t_j]
  + \sum_{k=0}^{\Delta\ell-1} {\lambda^*}^{k}\,\beta_{j,m} \right\vert
= \left\vert -2\, z_m[t_j] + \sum_{k=0}^{\Delta\ell-1} {\lambda^*}^{k}\,\beta_{j,m} \right\vert 
\end{equation}
By the reverse triangle inequality, followed by the triangle inequality on the sum,
\begin{equation}
|\Delta z_m(\lambda^*)|
\ge \left\vert \bigl\vert-2\,z_m[t_j]\bigr\vert - \Bigl\vert -\sum_{k=0}^{\Delta\ell-1} {\lambda^*}^{k}  \beta_{j,m} \Bigr\vert \right\vert
\ge 2|z_m[t_j]| - \Delta\ell\,|\beta_{j,m}| 
\label{upperbound}
\end{equation}

Combining the two bounds (Eq.~\ref{lowerbound} and~\ref{upperbound}),
\begin{equation}
|\Delta z_m(r)| \le |z_m[t_j]| + \Delta\ell\,|\beta_{j,m}|
< 2|z_m[t_j]| - \Delta\ell\,|\beta_{j,m}|
\le |\Delta z_m({\lambda^*})| 
\end{equation}
which means when $|z_m[t_j]| > 2\Delta\ell\,|\beta_{j,m}|$, the inequality $|\Delta z_m(r)| < |\Delta z_m({\lambda^*})|$ is strict for all $r\in[0,1]$ and $\Delta\ell \ge 2$. Hence, the optimum must be complex-valued. \\
\end{enumerate}

The two terms therefore favor opposite unit-circle strategies: when $|z_m[t_j]|$ is sufficiently large relative to $\Delta\ell\,|\beta_{j,m}|$, the first term dominates and sustained oscillations maximize $|\Delta z_m|^2$. Conversely, when $z_m[t_j]$ is sufficiently small, the second term dominates and pure integration is preferred.

\subsubsection{Different categories of one item}
From Eq.~\ref{app_sep_cat}
\begin{equation}
\vert\Delta z \vert^2 = \left\vert\sum_{k=0}^{\ell_j-1}\lambda_m^{T_j+k}\right\vert^2\,\left|\Delta\beta_{j,m}\right|^2
\end{equation}
With the same argument for Eq.~\ref{app_sep_dur_smallz}, $\vert\Delta z \vert^2$ is maximized when $\lambda = 1$. Hence, a single item’s category is best maintained by a non-decaying, non-oscillatory mode.

\subsubsection{Different orders of two items}
From Eq.~\ref{sep_order}
\begin{equation}
\vert\Delta z\vert^2 = 
\left\vert \lambda_m^{T_p} - \lambda_m^{T_j} \right\vert^2 \left\vert \sum_{k=0}^{\ell-1}\lambda_m^{k} \right\vert^2 \left|\Delta\beta_{j,m}\right|^2
= \left\vert \sum_{k=0}^{\ell-1}\lambda_m^{T_p +k} - \sum_{k=0}^{\ell-1}\lambda_m^{T_j +k}\right\vert^2 \left|\Delta\beta_{j,m}\right|^2
\end{equation}

Let 
\begin{equation}
g(\lambda_m) = \sum_{k=0}^{\ell-1}\lambda_m^{T_p +k} - \sum_{k=0}^{\ell-1}\lambda_m^{T_j +k}
\end{equation}
and it is obvious that $g(\lambda_m)$ is a polynomial of $\lambda_m$ with real valued coefficients ($-1, 0, 1$), when $\ell \ge 10$ and $T_p > T_j \ge 0$. By the same argument following Eq.~\ref{optimal_real} in the main text, $|\Delta z_m|^2$ is maximized by a unit-modulus mode with $\lambda_m \neq 1$. Hence, the relative order of two items is best maintained by a non-decaying, oscillatory mode.

\clearpage
\section{Reparameterize Delayed RNN to be Markovian}
\label{app::repara}
\subsection{Define the delay-augmented dynamical system}
We can rewrite the state update equation of the RNNs based on the unique values of the transmission delays $d$ in the network
\begin{equation}
\label{originalRNN}
\bm{x}[k+1] = (1-\alpha)\, \bm{x}[k] + \alpha \, \phi \left( \sum_{d=0}^{d_{\text{max}}} \bm{W}_{\text{rec},-d}\, \bm{x}[k-d] + \bm{W}_{\text{in}} \, \bm{u}[k] + \bm{b} \right)
\end{equation}
where $\bm{W}_{\text{rec},-d}$ contains only the elements of $\bm{W}_{\text{rec}}$ associated with a time delay of $d$, with all other entries set to zero. There are $N$ units in this dynamical system, i.e. $\bm{x}[k] \in \mathbb{R}^{N}$, then we can reparameterize

\begin{equation}
\bm{\tilde{x}}[k] = \left(\begin{array}{c} 
\bm{x}[k-d_{\text{max}}] \\ 
\bm{x}[k-d_{\text{max}}+1] \\ 
\bm{x}[k-d_{\text{max}}+2] \\ 
\vdots \\ 
\bm{x}[k] 
\end{array}\right)
\end{equation}
Then the equation \ref{originalRNN} can be rewritten as 
\begin{equation}
\bm{\tilde{x}}[k+1] = \bm{\tilde{C}} \bm{\tilde{x}}[k] + 
\alpha\, \phi \left( \bm{\tilde{W}}_{\text{rec}}\, \bm{\tilde{x}}[k] + \bm{\tilde{W}}_{\text{in}}\, \bm{u}[k]+ \bm{\tilde{b}} \right)
\end{equation}
where
\begin{equation}
\bm{\tilde{C}} = \left(\begin{array}{ccccc}
\bm{0}_{N} & \bm{I}_{N} & & &\\ 
& \bm{0}_{N} & \bm{I}_{N} & & \\ 
& & \ddots & \ddots & \\ 
& & & \bm{0}_{N} & \bm{I}_{N}\\
& & &  & (1-\alpha) \bm{I}_{N}
\end{array}\right) 
\in \mathbb{R}^{N(d_{\text{max}}+1) \times N(d_{\text{max}}+1)}\\
\end{equation}

\begin{equation}
\bm{\tilde{W}}_{\text{rec}} = \left(\begin{array}{ccccc}
\bm{0} & \bm{0} & \cdots &  \bm{0} & \bm{0}\\ 
\bm{0} & \bm{0} & \cdots &  \bm{0} & \bm{0}\\ 
\vdots & \vdots & \ddots &  \vdots & \vdots\\ 
\bm{0} & \bm{0} & \cdots &  \bm{0} & \bm{0}\\ 
\bm{W}_{\text{rec},\ -d_{\text{max}}} & \bm{W}_{\text{rec},\ -d_{\text{max}}+1} & \cdots & \bm{W}_{\text{rec},\ -1} & \bm{W}_{\text{rec},\ 0}\\ 
\end{array}\right) 
\in \mathbb{R}^{N(d_{\text{max}}+1) \times N(d_{\text{max}}+1)}\\
\end{equation}

\begin{equation}
\bm{\tilde{W}}_{\text{in}} = \left(\begin{array}{c}
\bm{0}\\
\bm{0}\\
\vdots\\
\bm{0}\\
\bm{W}_{\text{in}}\\
\end{array}\right) 
\in \mathbb{R}^{N(d_{\text{max}}+1) \times L}
\quad \quad \quad 
\bm{\tilde{b}} = \left(\begin{array}{c}
\bm{0}\\
\bm{0}\\
\vdots\\
\bm{0}\\
\bm{b}\\
\end{array}\right) 
\in \mathbb{R}^{N(d_{\text{max}}+1)}\\
\end{equation}

\subsection{Find the instantaneous Jacobian}
Define
\begin{equation}
\bm{F}(\bm{\tilde{x}}[k], \bm{u}[k]) \coloneq 
\bm{\tilde{C}} \bm{\tilde{x}}[k] + 
\alpha\, \phi \left( \bm{\tilde{W}}_{\text{rec}}\, \bm{\tilde{x}}[k] + \bm{\tilde{W}}_{\text{in}}\, \bm{u}[k]+ \bm{\tilde{b}} \right)
\end{equation}
then the instantaneous Jacobian evaluated at a $(\bm{\tilde{x}}[k], \bm{u}[k])$ is
\begin{equation}
\bm{J}_{\bm{\tilde{x}}}[k]
=\left.\frac{\partial \bm{F}}{\partial \bm{\tilde{x}}}\right|_{(\bm{\tilde{x}}[k], \bm{u}[k])}
=\bm{\tilde{C}}+\alpha \bm{\tilde{D}}_{\bm{\tilde{x}}}[k]\, \bm{\tilde{W}}_{\text{rec}}
\end{equation}
where
\begin{equation}
\bm{\tilde{D}}_{\bm{\tilde{x}}}[k]=\operatorname{diag}
\left(
    \nabla_{\bm{\tilde{x}}}\phi
        \left(
            \bm{\tilde{W}}_{\text{rec}} \bm{\tilde{x}}[k]+ \bm{\tilde{W}}_{\text{in}} \bm{u}[k] + \bm{\tilde{b}}
        \right) 
\right) 
\end{equation}
Note that only the last $N$ diagonal entries of $\bm{\tilde{D}}_{\bm{\tilde{x}}}[k]$ matter, because only the last $N$ rows of $\bm{\tilde{W}}_{\text{rec}}$ are nonzero. Hence, define
\begin{equation}
\bm{D}_{\bm{x}}[k] \coloneq \operatorname{diag}
\left( 
    \nabla_{\bm{x}}\phi
        \left(
            \sum_{d=0}^{d_{\text{max}}} \bm{W}_{\text{rec},-d} \, \bm{x}[k-d]+ \bm{W}_{\text{in}}\, \bm{u}[k]+\bm{b} 
        \right)
\right)
\end{equation}
For example, if $\phi$ takes the form of $\mathrm{tanh}$
\begin{equation}
\bm{D}_{\bm{x}}[k]=\operatorname{diag}\left(\mathrm{sech}^2
\left(
\sum_{d=0}^{d_{\text{max}}} \bm{W}_{\text{rec},-d} \ \bm{x}[k-d]+ \bm{W}_{\text{in}} \bm{u}[k]+\bm{b} 
\right)
\right)
\qquad \in [0,1]^{N \times N}
\end{equation}
To rewrite the Jacobian compactly, let
\begin{equation}
\label{compact}
\bm{G}_{-d}[k] \coloneq \alpha \bm{D}_{\bm{x}}[k] \ \bm{W}_{\text{rec},-d} \quad(d = 0, 1, \ldots, d_{\text{max}})
\end{equation}
then
\begin{equation}
\label{Jacobian}
\boxed{
\bm{J}_{\bm{\tilde{x}}}[k]=\left(\begin{array}{ccccc}
\bm{0} & \bm{I}_{N} & \bm{0} & \cdots & \bm{0} \\
\bm{0} & \bm{0} & \bm{I}_{N} & \cdots & \bm{0} \\
\vdots & \vdots & \ddots & \ddots & \vdots \\
\bm{0} & \bm{0} & \cdots & \bm{0} & \bm{I}_{N} \\
\bm{G}_{-d_{\text{max}}}[k] & \bm{G}_{-d_{\text{max}}+1}[k] & \cdots & \bm{G}_{-1}[k] & (1-\alpha) \bm{I}_{N} + \bm{G}_0[k]
\end{array}\right)
}
\end{equation}
\\
This is a block companion matrix, whose eigen vector $\bm{\tilde{v}}$ of an eigen value $\lambda$ has the block Vandermonde structure
\begin{equation}
\bm{\tilde{v}}[k] = \left(\begin{array}{c} 
\bm{v}[k] \\ 
\lambda[k] \bm{v}[k] \\ 
\lambda[k]^2 \bm{v}[k] \\ 
\vdots \\ 
\lambda[k]^{d_{\text{max}}} \bm{v}[k] 
\end{array}\right) \in \mathbb{C}^{N(d_{\text{max}}+1)}
\quad \quad
\bm{v}[k] \in \mathbb{C}^{N}
\end{equation}
In this form, a segment $\lambda^{d_{\text{max}}-d}\bm{v}$ representing a $d$-step delay exhibits a phase lag and scaling determined by $\lambda^{-d}$. This block Vandermonde structure in the eigenvectors is a direct mathematical consequence of the system's intrinsic time delays, which naturally require an augmented state space to recover the Markov property. This inherent structure parallels the representations used in data-driven delay embedding techniques, such as Hankel-DMD or HAVOK (\cite{arbabi2017ergodic, brunton2017chaos, hirsh2021structured}.) These frameworks typically apply delay embedding to reconstruct state dynamics from measurements of non-delayed systems, motivated by Takens' theorem (\cite{takens1981detecting}). By contrast, our delayed difference equation natively evolves in a delay-embedded space, so applying delay-embedded DMD to the lower-dimensional observables $\bm{x}[k]$ is essential to faithfully recover this system's underlying dynamics.

\clearpage
\section{DMD fit's accuracy}
\label{DMDaccuracy}

\subsection{Stimulus period}

\subsubsection{Duration sweep}

\begin{figure}[H]
\centering
\includegraphics[width=1\textwidth]{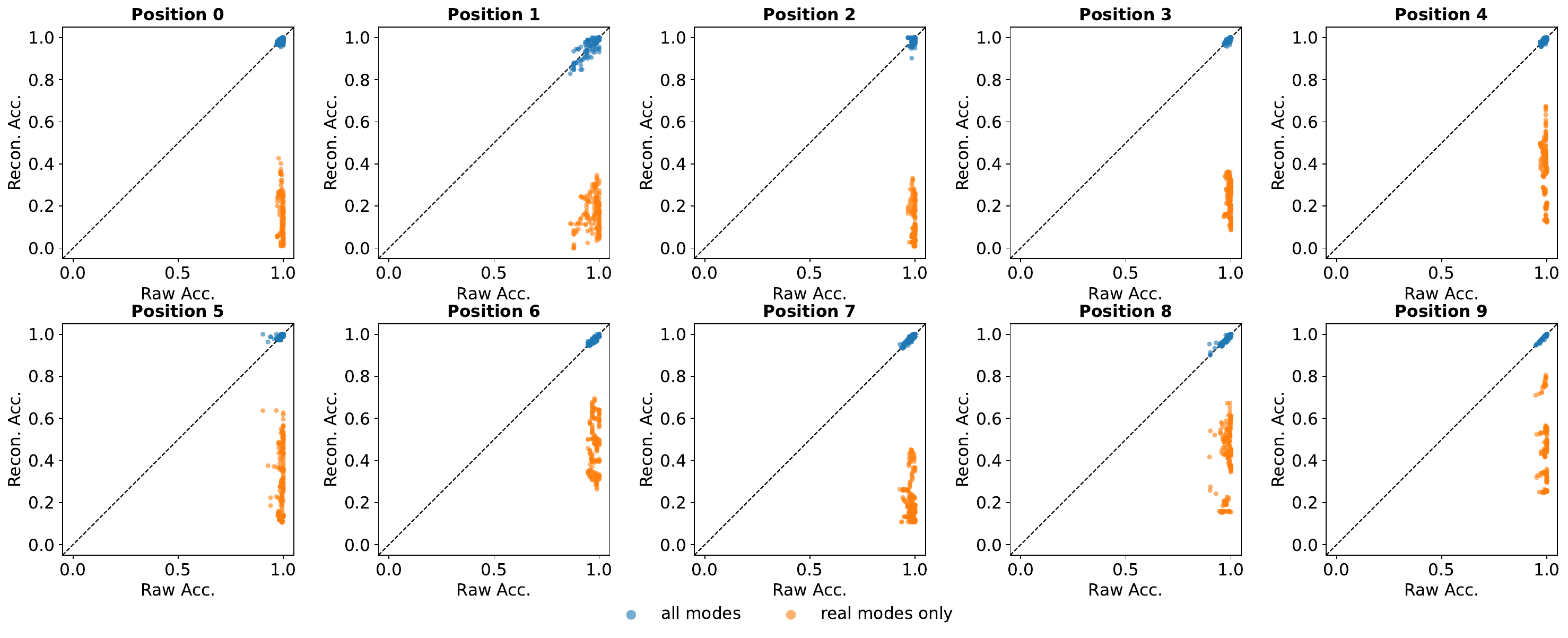}
\caption{Recall accuracy of the original network versus recall accuracy after its state is replaced by the DMD reconstruction. The blue scatters represent the reconstruction with all 80 DMD modes (truncated SVD), and the orange scatters, with only real modes if they exist. 
The duration sweep experiment is repeated for each of the 10 categories of the symbol whose duration is varied: in each repetition, the category of that symbol is held fixed while its duration is swept, so there are 210 blue scatters in each panel. 
It is obvious that though real modes are often found by DMD, they are far from sufficient for representing the dynamics. The oscillatory modes are necessary. }
\end{figure}

\subsubsection{Category sweep}

\begin{figure}[H]
\centering
\includegraphics[width=1\textwidth]{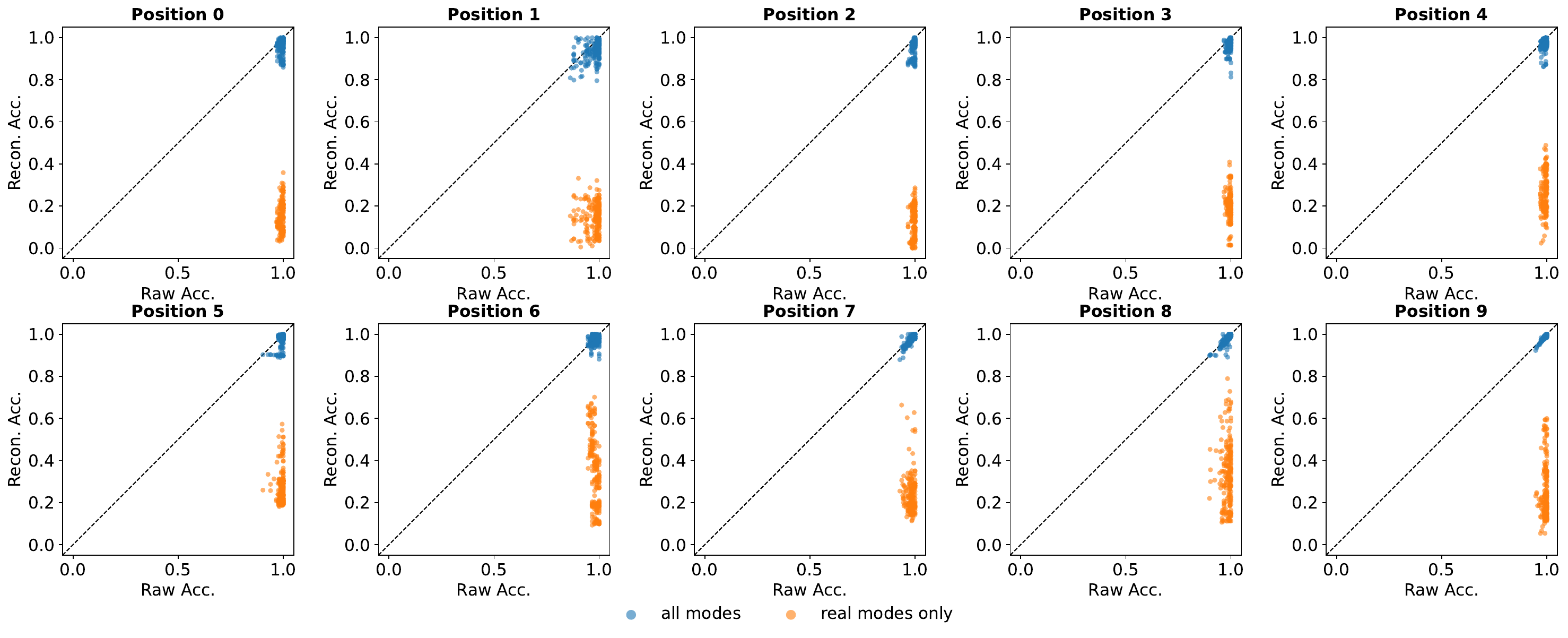}
\caption{The category sweep experiment is repeated for each of the 21 durations (10--30 time steps) of the symbol whose category is varied: in each repetition, the duration of that symbol is held fixed while its category is swept. Again, the oscillatory modes are necessary.}
\end{figure}

\clearpage
\subsection{Memory retention period}
\subsubsection{Duration sweep}

\begin{figure}[H]
\centering
\includegraphics[width=1\textwidth]{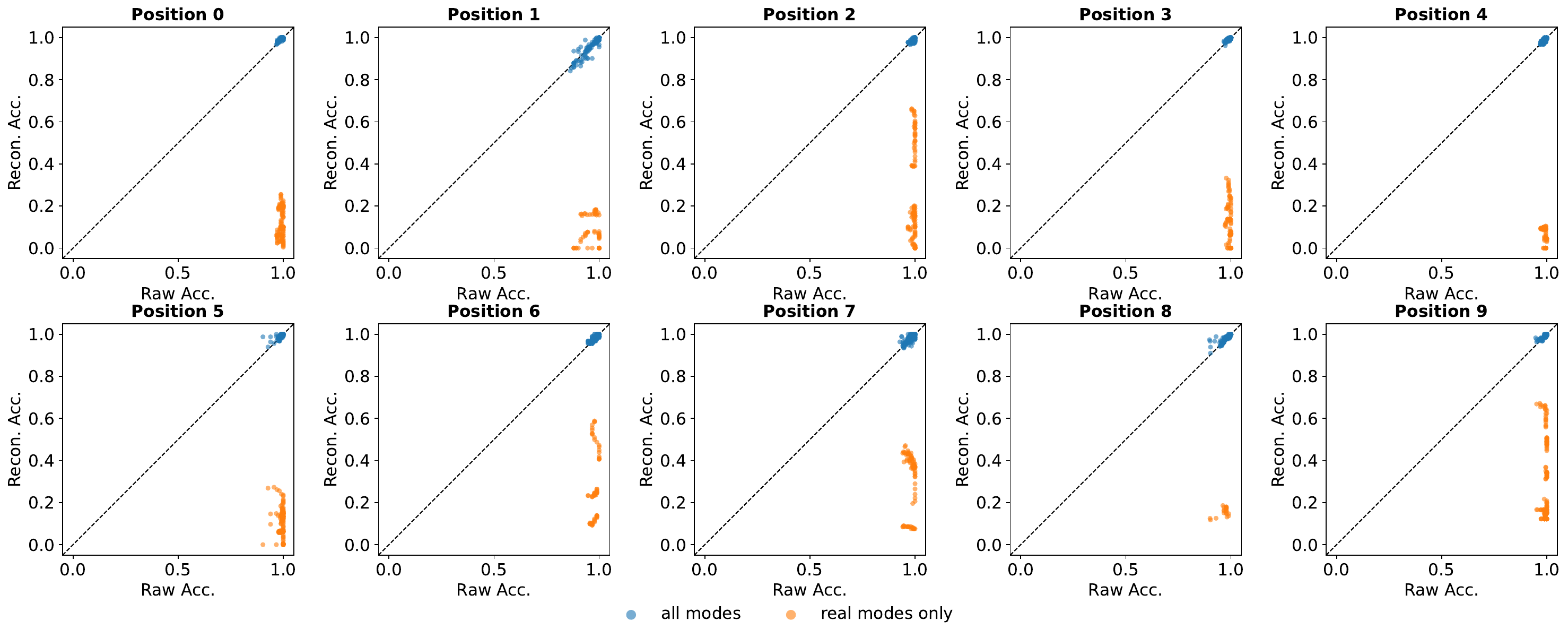}
\end{figure}

\subsubsection{Category sweep}
\begin{figure}[H]
\centering
\includegraphics[width=1\textwidth]{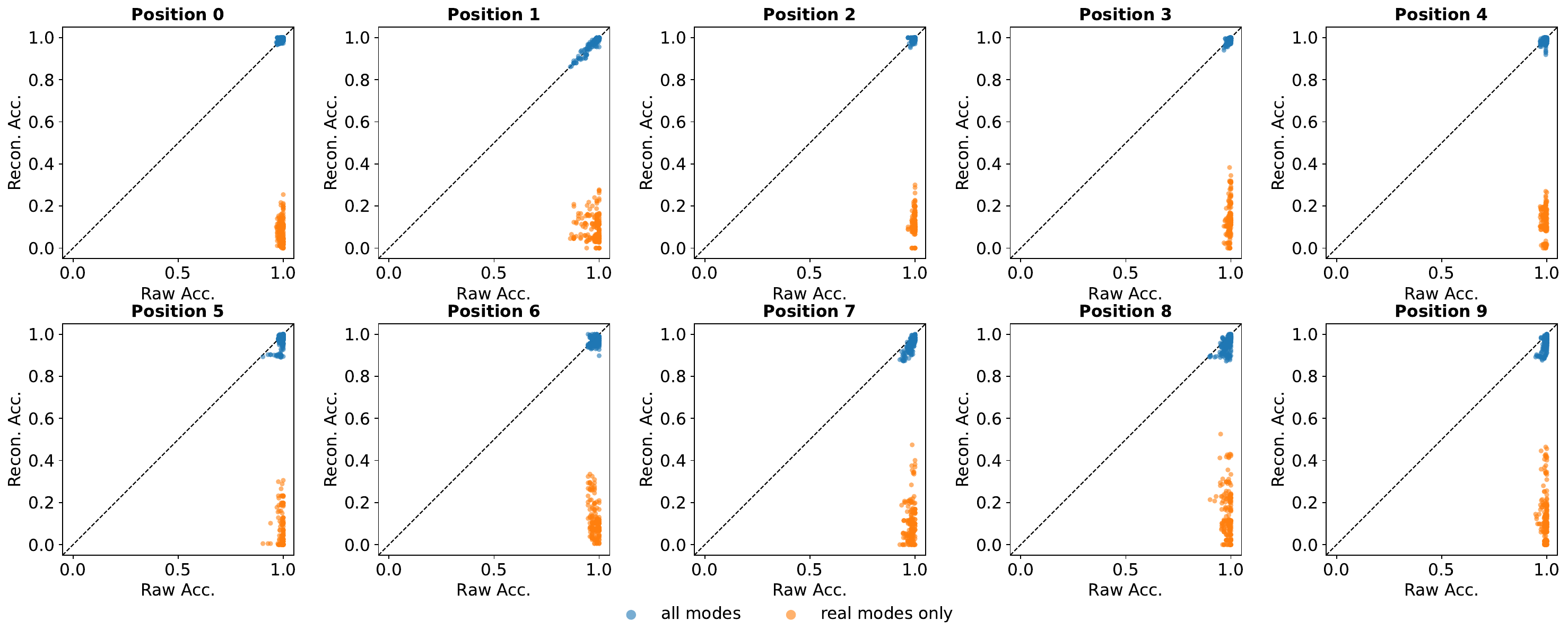}
\end{figure}

\clearpage
\subsection{Recall period}
\subsubsection{Duration sweep}
\begin{figure}[H]
\centering
\includegraphics[width=1\textwidth]{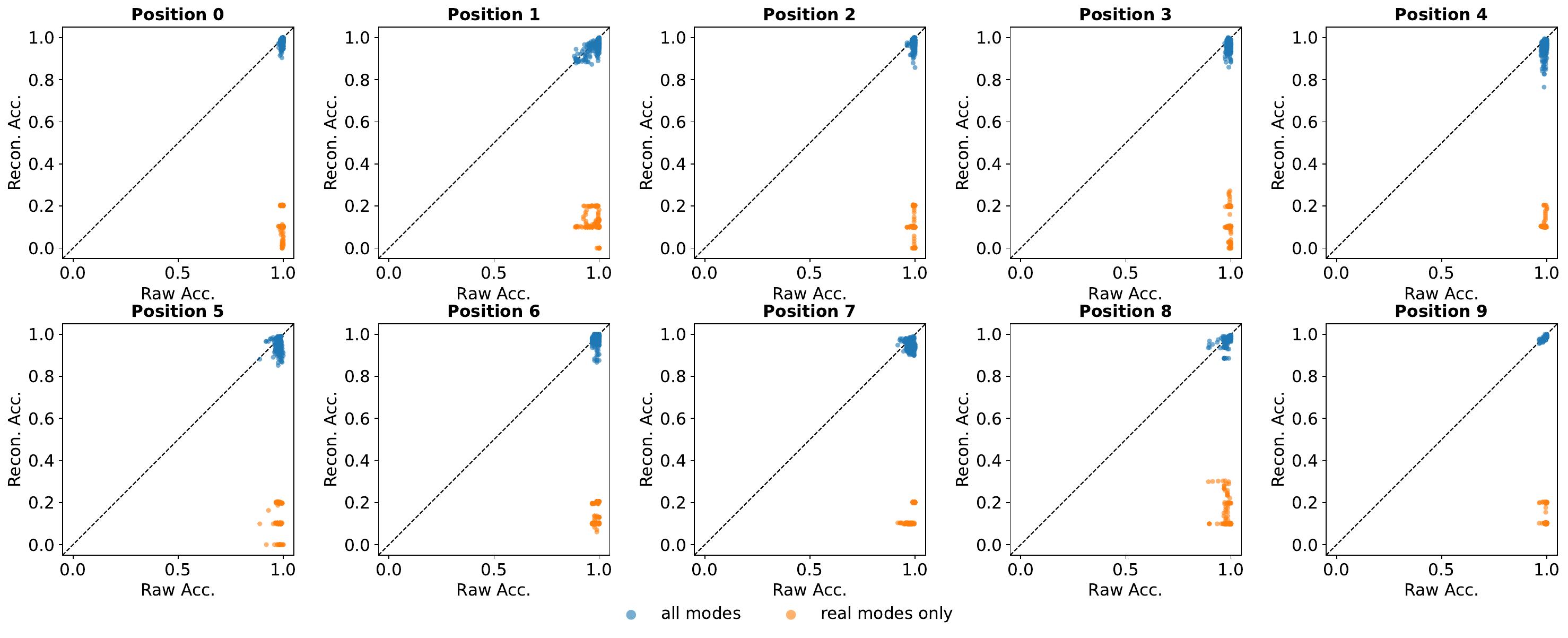}
\end{figure}

\subsubsection{Category sweep}
\begin{figure}[H]
\centering
\includegraphics[width=1\textwidth]{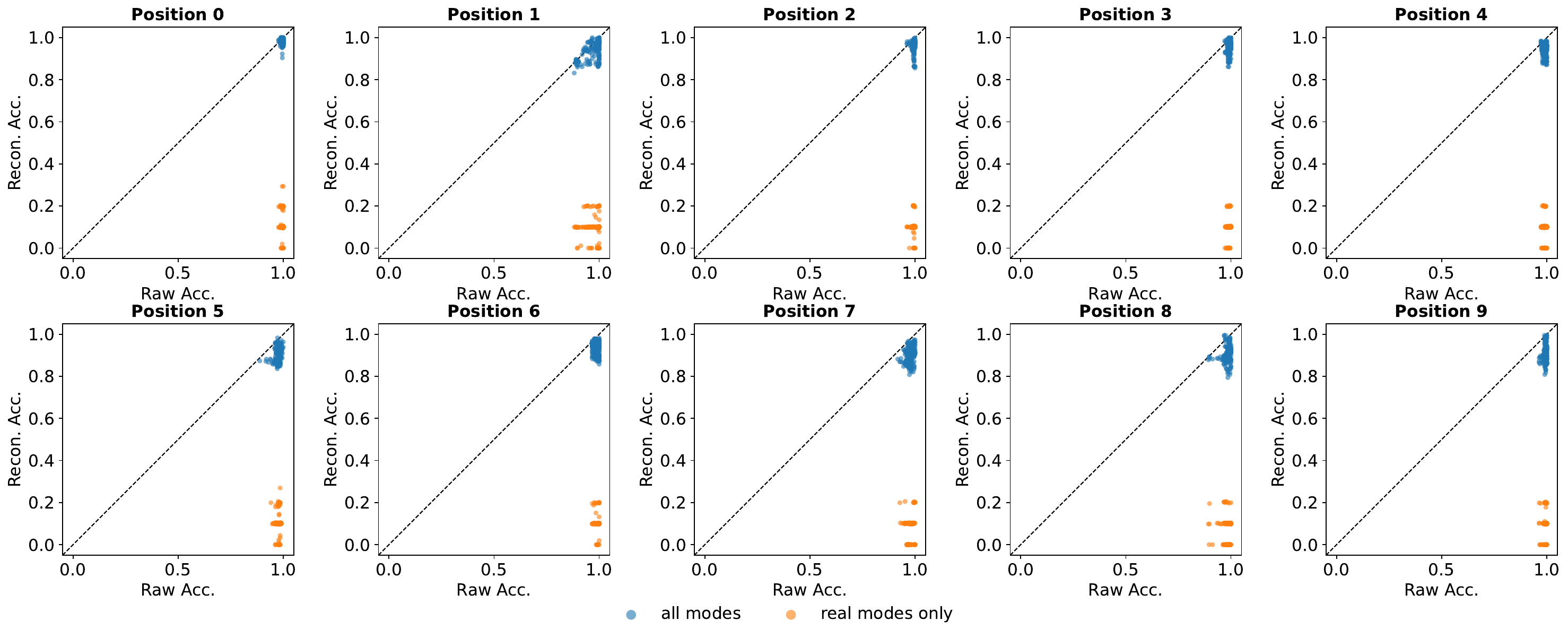}
\end{figure}